\documentclass[11pt,a4paper]{article}
\usepackage[utf8]{inputenc}
\usepackage[T1]{fontenc}
\usepackage{lmodern}
\usepackage{microtype}
\usepackage{amsmath,amssymb,amsthm}
\usepackage{booktabs}
\usepackage{array}
\usepackage[margin=1in]{geometry}
\usepackage[round,authoryear]{natbib}
\usepackage{xcolor}
\usepackage{tikz}
\usetikzlibrary{arrows.meta,fit}
\usepackage{pgfplots}
\pgfplotsset{compat=1.18}
\usepackage[most]{tcolorbox}
\usepackage[colorlinks=true,linkcolor=blue!50!black,citecolor=blue!50!black,urlcolor=blue!50!black]{hyperref}

\newcommand{\lean}[1]{{\let\_\leanunderscore\texttt{#1}}}
\newcommand{\leanunderscore}{\textunderscore\allowbreak}

\newtheorem{theorem}{Theorem}
\newtheorem{proposition}[theorem]{Proposition}
\newtheorem{lemma}[theorem]{Lemma}
\newtheorem{corollary}[theorem]{Corollary}
\theoremstyle{definition}
\newtheorem{definition}[theorem]{Definition}
\theoremstyle{remark}

\newtcolorbox[use counter=boxctr]{iitbox}[2][]{breakable, enhanced, colback=black!3, colframe=black!55,
  boxrule=0.6pt, arc=1mm, left=6pt, right=6pt, top=4pt, bottom=4pt, fonttitle=\bfseries,
  title={Box~\thetcbcounter. #2}, #1}

\newcommand{\phis}{\varphi_{\mathrm s}}
\newcommand{\ii}{\mathit{ii}}

\title{When does an integrated system have a feedforward twin?\\[2pt]
\large Noise, size and the location of integration in integrated information theory}
\author{José R. Portillo\\[3pt]
\normalsize Instituto Universitario de Investigación de Matemáticas,\\
\normalsize Universidad de Sevilla (IMUS), Spain\\
\normalsize Dpt.\ de Matemática Aplicada 1, Universidad de Sevilla, Spain\\
\normalsize josera@us.es\quad ORCID 0000-0002-0940-068X
\and
Fernando Soler-Toscano\thanks{Corresponding author: fsoler@us.es}\\[3pt]
\normalsize Dpt.\ de Filosofía, Lógica y Filosofía de la Ciencia, Universidad de Sevilla, Spain\\
\normalsize fsoler@us.es\quad ORCID 0000-0003-1953-4136}
\date{}

\begin{document}
\maketitle

\begin{abstract}
Integrated information theory holds that what a system computes does not settle whether it is
conscious: a recurrent, integrated system and a feedforward system with the same behaviour can differ
in consciousness. The unfolding argument turns this into an objection. Both rely on functionally
equivalent feedforward ``twins''. In the current version of the theory only noisy systems can be
integrated, so the published twins, all deterministic, no longer separate integrated from
non-integrated systems. We ask when a noisy integrated system has a twin of binary units, each possibly keeping its state, that follows
it exactly, step by step, and how large it must be. Renaming the states is not enough: a
reversible recurrent system whose units are all noisy has no twin of its own size. Adding units can be
enough: a noisy network of exclusive-or gates whose noiseless dynamics repeats after a power-of-2
number of steps has a twin without any complex, with one extra unit per noisy unit, at every noise
level. There can be a price: if the noiseless dynamics has a cycle whose length is not a power of~2,
every twin has at least $\log_2(1/\varepsilon)+1$ units, where $\varepsilon$ is the probability of leaving
it. This price is large only for nearly deterministic systems. Read through a fixed map, a twin makes the same transitions and differs in how states are
divided among units; whether that division belongs to the computation decides whether the theory asks
for more than computation. The numbered results are machine-checked.
\end{abstract}

\section{Introduction}\label{sec:intro}

Is there more to consciousness than computation? Integrated information theory (IIT)
\citep{Oizumi2014,Albantakis2023,Tononi2025} answers yes. It identifies consciousness with the
cause--effect structure of a physical system, and holds that a system can be conscious only if it is a
\emph{complex}: a set of units whose causal power on itself cannot be reduced to that of its parts. The
degree of this irreducibility is the \emph{system integrated information}~$\phis$, explained in
Box~\ref{box:iit}. For IIT, then, what matters is how a computation is implemented, not only what is
computed. In a purely \emph{feedforward} system, where influence flows in one direction only (here a
unit may still depend on its own previous state; Section~\ref{sec:setting}), no set of two or more units
has positive $\phis$ at any state; yet feedforward systems can reproduce the
behaviour of \emph{recurrent} ones, in which influence flows in directed cycles \citep[p.~37]{Albantakis2023}. In
IIT's words, ``being is not doing'' \citep[p.~36]{Albantakis2023}, and on this ground its authors
reject computational functionalism \citep{Tononi2025b} and deny that a computer that simulates a brain
must be conscious \citep{Findlay2024}.

Critics turn this consequence into an objection. According to the unfolding argument
\citep{Doerig2019}, IIT and other causal structure theories are either false or unfalsifiable: a
recurrent network can be replaced by a feedforward network with the same input--output function, and no
behavioural experiment can tell them apart. See \citet{Kleiner2021a} and \citet{Hanson2021} for formal
analyses of falsification, the replies of \citet{Tsuchiya2020}, \citet{Kleiner2020a}, \citet{Negro2020}
and \citet{Usher2021}, and the further discussion in \citet{Doerig2021} and \citet{Herzog2022}.
Whether IIT is a scientific theory at all is debated by \citet{IITConcerned2025} and \citet{Tononi2025b}.

Both sides rely on feedforward systems that are functionally equivalent to integrated ones. For the
equivalence that the unfolding argument needs, the same input--output function over a bounded time and
to any desired accuracy, their existence follows from approximation theorems \citep{Doerig2019}. The
classical unfoldings have more units than the original network and reproduce its input--output
behaviour, or in the words of \citet[Sect.~5(g)]{Tononi2015} approximate it, for a bounded number of
steps \citep[Fig.~21]{Oizumi2014}. IIT's own examples claim more: a feedforward system that follows the
original state by state. They keep the number of binary units and the transitions between the states of
the whole system, and only rename the states: a binary counter and its scrambled version \citep[Fig.~11]{Balduzzi2008}, the ``isomorphic feed-forward philosophical zombies'' of
\citet{Hanson2019}, the tollbooth circuits of \citet{Hanson2021}, the reversible systems with a common 8-cycle of \citet{Albantakis2019}, and the three
systems of \citet[Fig.~8]{Albantakis2023}, two of them integrated and the third feedforward. We call a
feedforward system that behaves exactly like a given system, step by step, a feedforward \emph{twin} of
it (Definition~\ref{def:twin}): a second realisation of the same computation, in the sense in which
computations are said to be multiply realisable. For this stronger equivalence little is known. For
deterministic systems, \citet{Hanson2019} characterise the twins that only rename the states, using the
classical theory of cascade (loop-free) decomposition \citep{Hartmanis1962,Hartmanis1966}, but note that it is
not known in advance which computations admit one; for reversible dynamics of binary units the classical
criterion of Theorem~\ref{thm:det} answers this.

We work with the current version of IIT~4.0, as revised by \citet{Mayner2026} and endorsed by
\citet{Tononi2025} (Box~\ref{box:iit}; henceforth, the 2026 version). In this version a system can be
integrated only if its units, at the level of description at which they are taken (their \emph{grain}),
behave with some indeterminism. The deterministic examples just mentioned are therefore not integrated,
and the question of twins must be asked for systems with noise. Only the values of $\phis$, and with
them which single units are complexes, depend on this version; the existence and size of twins do not,
and these results apply to any theory that ties consciousness to recurrent causal structure
(Section~\ref{sec:discussion}).

\paragraph{Contributions.} We ask when a noisy integrated system has a binary feedforward twin, and how
many units the smallest one has: its \emph{price} (Table~\ref{tab:summary}). Three answers organise the
results (Section~\ref{sec:results}). \emph{Renaming the states is not enough.} It can move the complex
of the smallest integrated pair into a single unit, with the same $\phis$ and half the structure
integrated information~$\Phi$, but it never yields a twin of a reversible recurrent system whose units
are all noisy. \emph{Adding units can be enough.} When the \emph{skeleton}, the dynamics without the
noise, and the flips of the noisy units generate a group whose order is a power of~2, there are twins
without any complex, with one extra unit per noisy unit, at every noise level. \emph{Some systems pay a price.} When the skeleton has a cycle
whose length is not a power of~2, every binary twin has at least $\log_2(1/\varepsilon)+1$ units, where
$\varepsilon$ is the probability of leaving the skeleton; the
bound is large only for nearly deterministic systems, which the 2026 version counts as barely integrated
(Lemma~\ref{lem:phibound}). An isomorphic twin differs from the original only in how the states are divided
among units; a larger twin also has several states for each state of the original. Whether IIT asks for ``more than
computation'' therefore depends on whether these differences count as part of the computation
(Section~\ref{sec:discussion}).

For reversible deterministic dynamics the existence of twins is settled by classical results on cascade (loop-free)
decomposition and on periodic orbits, which we state as the zero-noise limit of ours; Theorems~\ref{thm:noiso}
and~\ref{thm:tradeoff} and Lemma~\ref{lem:phibound} are new, and Table~\ref{tab:summary} marks the rest. All the numbered
results are verified in the proof assistant Lean~4 \citep{deMoura2021}, a program that checks every
step of a proof against the rules of logic (Supplementary Text~\ref{app:formal}).

\begin{table}[t]
\centering\footnotesize
\begin{tabular}{@{}>{\raggedright}p{0.2\textwidth}>{\raggedright}p{0.13\textwidth}>{\raggedright}p{0.2\textwidth}>{\raggedright}p{0.24\textwidth}>{\raggedright\arraybackslash}p{0.11\textwidth}@{}}
\toprule
System & Integrated? & Twin by renaming the states & Twin with more binary units & Source\\
\midrule
Deterministic, reversible & no ($\phis(s)=0$ for all $s$) & if and only if the order is a power of~2 &
  if and only if the order is a power of~2 (binary counter) & Thm~\ref{thm:det} (classical)\\\addlinespace
Swap with one noisy unit (minimal pair) & complex of two units & eight twins; each keeps a one-unit
  complex with the same $\phis$ and half the $\Phi$ & three units, no complex & Sect.~\ref{sec:same},
  Thm~\ref{thm:affine} (combination)\\\addlinespace
Reversible and recurrent, every unit noisy & yes in our examples & never & if skeleton and flips
  generate a group of order a power of~2 (e.g.\ linear networks): $2n$ units, no complex, any noise level
  & Thms~\ref{thm:noiso} (new), \ref{thm:affine} (combination)\\\addlinespace
Noisy, skeleton with a cycle of length not a power of~2 & yes in our examples (ring of three, noisy 3-cycle) & not if
  $\varepsilon<2^{-(n-1)}$ & at least $\log_2(1/\varepsilon)+1$ units; twins known only in special cases &
  Thm~\ref{thm:tradeoff}, Cor.~\ref{cor:skeleton} (new)\\\addlinespace
Noisy, skeleton of order a power of~2, group with the flips of order not a power of~2 & --- &
  never if every unit is noisy & open: no existence result and no lower bound (9856 of the 11264
  three-unit skeletons of order a power of~2, with noise on every unit) & Sect.~\ref{sec:adding}\\\addlinespace
Reversible machines with inputs & --- & if and only if the input maps generate a group of order a power of~2 &
  only under the same condition; with noise, at least $\log_2(1/(l\varepsilon))+1$ & Thm~\ref{thm:machines} (classical without noise)\\
\bottomrule
\end{tabular}
\caption{Binary feedforward twins: when they exist and how large they must be. The notions are defined
in Section~\ref{sec:setting}; $\varepsilon$ is the probability that the system leaves its skeleton in
one step, $n$ the number of units and $l$ the length of the shortest input word whose composed dynamics has a cycle of length not a power of~2. In the last column,
\emph{classical} marks known results restated here, \emph{combination} new combinations of classical tools,
and \emph{new} results first proved here.}\label{tab:summary}
\end{table}

\section{Framework and methods}\label{sec:setting}

\subsection{Systems of units}

IIT describes a physical system as a set of \emph{units}, each of which can be in one of finitely many
states; in this paper the units are mostly \emph{binary}, with states 0 and 1. A \emph{state} of the
system lists the states of all its units. As in IIT~4.0 \citep{Albantakis2023}, a unit is written with a
capital letter and its state with the lower-case one: for two binary units $U_1,U_2$ in states $u_1=0$
and $u_2=1$ we write the state of the system as the string $01$, and we write $\Omega$ for the set of all
states. The units are updated
in discrete time steps. Each unit computes its next state from the current state of the system,
possibly at random; given the current state, the units draw their next states independently of each
other. IIT calls such a system a \emph{substrate}. A prime marks the next time step: $s'$ is a next
state of the system and $u_i'$ the next state of unit~$U_i$. The \emph{transition probability}
$T(s'\mid s)$ is the probability of moving from state $s$ to state $s'$ in one step.

A system is \emph{deterministic} if every state has a single successor, given by a map $f:\Omega\to\Omega$, the
\emph{dynamics}. It is \emph{reversible} if, moreover, $f$ only permutes the states. A \emph{cycle} of
length~$k$ consists of $k$ states that $f$ visits one after another before it returns to the first (a cycle of the \emph{transition graph},
which joins each state to its possible successors). The
\emph{order} of a reversible dynamics is the least number of steps after which every state has returned
to itself. For example, the swap of Figure~\ref{fig:pair}, which exchanges the values of two units, has
order~2; a dynamics that cycles through three states, leaving the others fixed, has order~3.

A unit has \emph{noise of level~$\varepsilon$} if, after computing its next value, it flips it with
probability~$\varepsilon$, where $0<\varepsilon<\frac12$, independently of everything else. Setting
$\varepsilon=0$ gives a deterministic system, the \emph{skeleton} of the noisy one; a noisy system is
\emph{reversible} if its skeleton is. IIT regards this indeterminism as intrinsic to the units rather
than as something added to them \citep{Mayner2026}; we keep the word ``noise'' for brevity. Except in
Section~\ref{sec:inputs}, we consider systems without external inputs, or with inputs held constant.

Unit $U_j$ \emph{influences} unit $U_i$ if the next state of $U_i$ depends on the current state of
$U_j$. The \emph{dependency graph} has an arrow $U_j\to U_i$, also called a \emph{connection}, for each
such pair, including loops $U_i\to U_i$. We reserve \emph{loop} for an arrow $U_i\to U_i$; a closed path of arrows through several units is a \emph{directed cycle}. A system is \emph{feedforward} if its units can be ranked so that every
arrow between different units goes from a lower to a higher rank, that is, if its dependency graph
has no directed cycle (a ranking is a topological order); the unit of lowest rank then receives
nothing from the others. Feedforward is meant as in cascade (loop-free) decomposition
\citep{Hartmanis1962,Hanson2019}: a unit may keep a state of its own, through a loop. The update of a
deterministic binary feedforward system is a \emph{triangular} map: the new value of each unit depends
only on the units of equal or lower rank. A system that is not feedforward is \emph{recurrent}; it is
\emph{strongly connected} if every unit can be reached from every other along the arrows.

\subsection{Integration}

Box~\ref{box:iit} explains how IIT computes $\phis(s)$, the system integrated information of a system in
a given state~$s$. We say that a set of units $A$ is \emph{integrated} at state~$s$ if $\phis(A,s)>0$,
and \emph{integrated} if this holds at some state. A complex must be integrated. One fact is used
repeatedly (cf.\ \citealp[p.~18]{Albantakis2023}, on systems that are not strongly connected;
\citealp[Supplement, Claim~1]{Findlay2024}, with the same proof).

\begin{lemma}\label{lem:corSC}
Let $S$ be a set of units, with the other units of the system as background. If $S$ splits into two
nonempty parts $A$ and $B$ such that no unit of $A$ receives an arrow from $B$, then $\phis(S,s)=0$ at
every state~$s$. In particular, no set of two or more units of a feedforward system is integrated.
\end{lemma}

Cutting the arrows from $B$ to $A$ cuts no actual dependency, so this partition loses no information
(Box~\ref{box:iit}, step~4), and a partition that loses nothing loses least per connection cut. In a
feedforward system, the unit of lowest rank in a set of two or more units can serve as $A$. The argument also holds with the background averaged on the cause
side (Box~\ref{box:iit}, step~6), whose weights do not depend on the candidate cause. So every integrated
set induces a strongly connected subgraph of the dependency graph, inside one of its strongly connected
components; these are single units exactly when the system is feedforward.

\begin{iitbox}[label=box:iit]{System integrated information in IIT~4.0}
We follow IIT~4.0 \citep{Albantakis2023} as revised by \citet{Mayner2026}, restricted to what this paper
needs: the value $\phis(s)$ of the system integrated information of a whole system in a given
state~$s$. The revision adds intrinsic differentiation (step~3) to the 2023 formulation
\citep{Albantakis2023,Marshall2023}, in which deterministic systems can be integrated (the
deterministic swap of Figure~\ref{fig:pair} has $\phis(s)=2$ ibits at every state). It revises only the
intrinsic information and $\phis$; distinctions, relations and $\Phi$ (step~6) keep their 2023
definitions. Lemma~\ref{lem:corSC} holds in both versions; all other values of $\phis$ here are for the
2026 version.

\medskip\noindent Logarithms are in base~2, and the quantities of this box are measured in intrinsic bits,
or \emph{ibits} \citep[p.~15]{Albantakis2023}; we keep ``bit'' for binary digits; the rest of our notation is in Supplementary Text~\ref{app:worked}.

\medskip\noindent\textbf{1. The system's own perspective.} IIT reads the causal powers of the system off
its transition probabilities. It asks what the current state $s$ specifies about the next state (its
\emph{effect}) and about the previous one (its \emph{cause}). To do so from the system's own
perspective, without assumptions about how it was prepared, all states are treated as equally likely
beforehand. The \emph{unconstrained} probability of a state $s'$ is then the average
$q(s')=\frac1{|\Omega|}\sum_rT(s'\mid r)$ over all states~$r$: the probability of reaching $s'$ when nothing
is known about the current state. The probability that the previous state was $\tilde s$, given the
current state $s$, is given by Bayes' rule with equal prior probabilities:
$c(\tilde s\mid s)=T(s\mid\tilde s)/\sum_rT(s\mid r)$.

\medskip\noindent\textbf{2. Specification.} The \emph{intrinsic specification} of a candidate next
state $s'$ (in the 2023 formulation, its intrinsic information) is
\[
  i^e_{\mathrm{spec}}(s,s')=T(s'\mid s)\,\log\frac{T(s'\mid s)}{q(s')}\,:
\]
how likely $s'$ is after $s$, times how much more likely than beforehand. The candidate that maximises
it is the \emph{specified effect} $s_e$ \citep[Eq.~12]{Mayner2026}. On the cause side, the
specification of a candidate previous state $\tilde s$ is $i^c_{\mathrm{spec}}(s,\tilde s)=c(\tilde
s\mid s)\log\bigl(T(s\mid\tilde s)/q(s)\bigr)$, and its maximiser is the \emph{specified cause} $s_c$.

\medskip\noindent\textbf{3. Differentiation.} A state specifies something for the system itself only if
other states were possible. The \emph{intrinsic differentiation} is $i^e_{\mathrm{diff}}=-\log
T(s_e\mid s)$ on the effect side and $i^c_{\mathrm{diff}}=-\log c(s_c\mid s)$ on the cause side; it is
$0$ when the specified state is certain. On each side IIT takes the smaller of specification and
differentiation, and the \emph{intrinsic information} $\ii(s)$ is the smaller of the two sides
\citep[Eq.~13]{Mayner2026}.

\medskip\noindent\textbf{4. Integration across a partition.} A \emph{directed partition} $\theta$
splits the units into two or more parts and cuts the connections between parts, in one direction or in
both. A unit whose input is cut receives a random value in its place, each value being equally likely.
This gives the partitioned transition probabilities $T^\theta$. How much the cut reduces the
probability of the specified effect is measured by
\[
  \varphi_e(s,\theta)=T(s_e\mid s)\,\log\frac{T(s_e\mid s)}{T^\theta(s_e\mid s)},
\]
and on the cause side by $\varphi_c(s,\theta)=c(s_c\mid s)\log\bigl(T(s\mid s_c)/T^\theta(s\mid
s_c)\bigr)$; both are set to $0$ if negative, and $\varphi(s,\theta)$ is the smaller of the two. A cut
that changes no probability has $\varphi(s,\theta)=0$. IIT then looks for the cut that matters least.
The \emph{minimum partition} $\theta^*$ is the partition with the least $\varphi(s,\theta)$ per
connection cut, that is, the least $\varphi(s,\theta)/\|\theta\|$, where $\|\theta\|$ counts the
possible connections that $\theta$ cuts (between equal ratios, IIT prefers the larger $\varphi$).

\medskip\noindent\textbf{5. System integrated information} \citep[Eq.~23]{Mayner2026}.
\[
  \phis(s)=\min\{\varphi(s,\theta^*),\ \ii(s)\}.
\]
A system of a single unit has no directed partition, and for it $\phis(s)=\ii(s)$
\citep[Eq.~14]{Mayner2026}. In words, $\phis(s)$ is positive only if the state~$s$ specifies a cause and
an effect, other states were possible, and every cut makes a difference.

\medskip\noindent\textbf{6. Complexes and $\Phi$.} A set of units $A$ is a complex at state~$s$ if
$\phis(A,s)$ is positive and larger than $\phis(B,s)$ for every other set $B$ that overlaps it
\citep[Eq.~26]{Albantakis2023}; IIT then searches the remaining units in the same way. If overlapping
sets tie, the complex is the one with the larger \emph{structure integrated information}~$\Phi$
\citep[S1 Text]{Albantakis2023}. $\Phi$ measures the whole cause--effect structure that the set
specifies: it adds up the integrated information of all its \emph{distinctions}, the causes and effects
specified by subsets of its units, and of the relations among them. We only report values of $\Phi$
computed with PyPhi \citep{Mayner2018}, the reference software for IIT. For a set of units inside a
larger system, the units outside it are held in their current state on the effect side; on the cause
side their previous states are averaged, separately for each unit of the set, with the probabilities
that the current state of the whole system gives them \citetext{\citealp[Eqs.~3--4]{Albantakis2023};
\citealp[Eq.~2]{Mayner2026}}. A set with $\phis(A,s)=0$ is not integrated at~$s$ and is no complex
there.

\medskip\noindent\textbf{Worked example: the noisy swap} (Figure~\ref{fig:pair}). The first unit copies
the second, $u_1'=u_2$; the second copies the first, $u_2'=u_1$, with noise of level $\varepsilon$. From
$s=ab$ the system moves to $ba$ with probability $1-\varepsilon$ and to $b\bar a$ with probability
$\varepsilon$, where $\bar a=1-a$; every state has $q=\frac14$. The specified effect is $ba$, with
specification $(1-\varepsilon)\log(4(1-\varepsilon))$ and differentiation $-\log(1-\varepsilon)$, and
the cause side gives the same values. Of the three distinct cuts, the one that cuts the input of the
noisy unit loses least per connection (for $\varepsilon=0.1$, in ibits):
\begin{center}\small
\begin{tabular}{lcccc}
cut & probability of $s_e$ & $\varphi_e(s,\theta)$ & connections cut & per connection\\
\hline
$U_1\to U_2$ & $0.5$ & $0.9\log1.8\approx0.763$ & 1 & $0.763$\\
$U_2\to U_1$ & $0.45$ & $0.9\log2=0.9$ & 1 & $0.9$\\
both & $0.25$ & $0.9\log3.6\approx1.663$ & 2 & $0.832$
\end{tabular}
\end{center}
So $\varphi(s,\theta^*)=(1-\varepsilon)\log(2(1-\varepsilon))$ and, at every state,
$\phis(s)=\min\{(1-\varepsilon)\log(2(1-\varepsilon)),\ -\log(1-\varepsilon)\}$, since the specification
always exceeds the first term. For $\varepsilon=0.1$ this is $\min\{0.763,0.152\}=0.152$ ibits
(Figure~\ref{fig:phieps}; the full calculation is in Supplementary Text~\ref{app:worked}). The noisy XOR
(exclusive or) of Figure~\ref{fig:pair}, in which $u_1'=u_1\oplus u_2$ and $u_2'=u_2$ with noise, has no
connection $U_1\to U_2$ to cut, so the two-unit system has $\phis(s)=0$. Its second unit on its own, with
the first as background, is the noisy COPY gate of \citet[Sect.~3.1]{Mayner2026}: a single unit, with
$\phis(\{U_2\},s)=\ii(\{U_2\},s)$, equal at every state to the $\phis$ of the whole swap and largest,
$0.427$ ibits, at $\varepsilon\approx0.256$. Finally, without noise the specified effect is certain, the differentiation
is $0$, and $\phis(s)=0$: in the 2026 version of IIT no system is integrated at a grain at which it is
deterministic. (At a coarser grain a deterministic system can be indeterministic
\citep[Sects.~2.2 and~4]{Mayner2026}; we do not treat macro units.)
\end{iitbox}

\subsection{Twins}

We want a feedforward system that behaves exactly like a given one. To compare systems with different
sets of states we group the states of the candidate twin $Q$ into \emph{blocks}, one for each state of
the original system $P$, through a map $h$ that sends each state of $Q$ to a state of $P$: the block of a
state $w$ of $P$ contains the states $v$ of $Q$ with $h(v)=w$, those that stand for~$w$. The map $h$ is a
\emph{lumping} if, from every state $v$ of $Q$, the probability of moving in one step into the block of a
state $w$ of $P$ equals the probability that $P$ moves from $h(v)$ to $w$:
\[
  \sum_{v':\,h(v')=w}T_Q(v'\mid v)=T_P(w\mid h(v))\qquad\text{for all $v$ and $w$.}
\]
This is the lumpability of Markov chains \citep{Kemeny1960}, systems of states with transition
probabilities that need not be built from units, here from one system onto another. Then
$Q$, observed only through the block it is in, is indistinguishable from $P$: it produces the same
sequences of states with the same probabilities, step by step and over any number of steps, and so the
same outputs, if the outputs of $P$ are read off the blocks. In the philosophy of computation, $h$ is
the kind of mapping under which a physical system implements a finite-state automaton
\citep{Chalmers2011}. It constrains every transition from every state, with
its probability, but without inputs it is weak: a system with a clock and a dial implements every
finite-state automaton without inputs \citep{Chalmers1996b}, as the counter of Theorem~\ref{thm:det}
illustrates. Our lower bounds hold for every~$h$. The lumping \emph{covers every state} of $P$ if no
block is empty, and $Q$ \emph{lumps onto} $P$ if it has a lumping onto $P$ that covers every state.

\begin{definition}\label{def:twin}
A \emph{feedforward twin} of a system $P$ is a feedforward system $Q$ with a lumping onto $P$ that
covers every state of $P$. It is \emph{isomorphic} if $Q$ has as many units as $P$, with the same sets
of states, and the lumping is a one-to-one renaming of the states, a \emph{recoding}.
\end{definition}

The map $h$ is fixed once and for all, but it can be any map: functional equivalence only requires that
the twin be indistinguishable from outside, not that its states encode those of $P$ in any particular
way. By Lemma~\ref{lem:corSC}, no set of two or more units of a twin is integrated, whatever
the original system. A single unit of a twin can still be a one-unit complex, or \emph{monad}
\citep[p.~32]{Albantakis2023}, as Section~\ref{sec:same} shows.

\subsection{Four choices}\label{sec:choices}

Our twins are exact, in lockstep (one step of the twin for each step of the original) and binary, and
each of these choices makes twins harder to find. A twin in this sense reproduces,
a fortiori, any output that is read off the states of the original, over any span of time, so the
existence results below (Proposition~\ref{prop:flag}, Theorem~\ref{thm:affine}) also hold under every
weaker standard of equivalence. The impossibility results and the lower bounds, in contrast, are
relative to the three choices, and relaxing any of them weakens or removes the obstruction
(Table~\ref{tab:criteria}). Silent steps, for instance, remove it (a counter with pauses;
Table~\ref{tab:criteria}). With units of $p$ states
($p$ prime) the criterion for isomorphic twins of Section~\ref{sec:price} becomes ``order a power of~$p$''
\citep[Lemma~2.2]{Maubach2011}; with units of at most $d$ states, a twin exists exactly when no cycle
length has a prime factor above~$d$, so the obstruction lies in the size of the units, not in the arrows
(Supplementary Text~\ref{app:new}), and a single unit with as many states as the system is always a twin,
though a vacuous one. With approximate
equivalence the bounds weaken gradually (Section~\ref{sec:price}). We keep binary units because IIT's
examples and those of \citet{Hanson2019} are binary, as are models of neurons that fire or not, and
lockstep because it is the standard under which the dissociation between behaviour and integration is
sharpest. A fourth choice goes the other way. Our feedforward systems may keep a state in a unit through
a loop, which the networks of the unfolding argument do not have (Section~\ref{sec:discussion}).
Without loops, no system that, like the noisy swap, never fully forgets its past has a lockstep
twin, since a network of $L$ layers forgets its state after $L$ steps (cf.\ \citealp{Robert1986}). The existence results are
relative to this notion of feedforward; the lower bounds hold a fortiori for the stricter one.

\begin{table}[t]
\centering\footnotesize
\begin{tabular}{@{}>{\raggedright}p{0.31\textwidth}>{\raggedright}p{0.21\textwidth}>{\raggedright\arraybackslash}p{0.4\textwidth}@{}}
\toprule
Standard of equivalence & Used by & A feedforward equivalent exists\\
\midrule
Same input--output function, bounded time, approximate & unfolding argument & always (approximation
  theorems)\\[2pt]
Same state sequence up to silent steps & --- & always, for reversible deterministic dynamics (a counter
  with pauses); open in general with noise\\[2pt]
Same state sequence, step by step, more binary units & this paper & reversible deterministic: if and only if
  the order is a power of~2; noisy: Theorems~\ref{thm:affine} and~\ref{thm:tradeoff}\\[2pt]
Same states renamed, same number of units & IIT's examples; \citet{Hanson2019} & reversible deterministic: if
  and only if the order is a power of~2; every unit noisy: never (Theorem~\ref{thm:noiso})\\
\bottomrule
\end{tabular}
\caption{Standards of functional equivalence between a recurrent system and a feedforward one, from the
weakest to the strongest, roughly: silent steps change the timing.}\label{tab:criteria}
\end{table}

\subsection{Methods}

Values of $\phis$ and $\Phi$ not derived in the text were computed with PyPhi \citep{Mayner2018}, with
its preset for the 2026 version. Twins were searched for with linear and mixed-integer programs, and
those reported are certified in exact rational arithmetic. The numbered results are machine-checked in
Lean~4; Supplementary
Text~\ref{app:formal} lists where the formal statements differ from the text and which computations are
only numerical.

\section{Results}\label{sec:results}

\subsection{Same transitions, different units}\label{sec:same}

The smallest example has two binary units (Figure~\ref{fig:pair}). In the \emph{swap} each unit copies
the other, $u_1'=u_2$ and $u_2'=u_1$, as in the ``couple'' of \citet[Fig.~2A]{Balduzzi2008} and the ``dyad'' of \citet{Chalmers2022}. In the
\emph{XOR}, the first unit computes the exclusive or of the two, $u_1'=u_1\oplus u_2$ (which is 1 exactly
when the two values differ), and the second keeps its value, $u_2'=u_2$. Nothing flows from $U_1$ to
$U_2$, so the XOR is feedforward. In both systems the second unit has noise of level~$\varepsilon$. The
recoding $\sigma(u_1,u_2)=(u_1,u_1\oplus u_2)$ renames the four states, $00\mapsto00$, $01\mapsto01$,
$10\mapsto11$, $11\mapsto10$, and turns the swap into the XOR with all its transition probabilities:
whenever the noisy swap moves from $s$ to $s'$ with some probability, the noisy XOR moves from
$\sigma(s)$ to $\sigma(s')$ with the same probability. The noisy XOR is therefore an isomorphic
feedforward twin of the noisy swap. A deterministic pair of the same kind is worked out by
\citet[Sect.~2.3.1]{Hanson2019}.

\begin{figure}[t]
\centering
\begin{minipage}[b]{0.42\textwidth}\centering
\begin{tikzpicture}[unit/.style={circle,draw,thick,minimum size=8mm,inner sep=0pt},
    nz/.style={font=\small,inner sep=1pt},
    >={Stealth[length=2mm]}, every loop/.style={min distance=6mm,looseness=7}]
  \node[unit] (a1) at (0,0)   {$U_1$};
  \node[unit] (a2) at (1.5,0) {$U_2$};
  \draw[->,thick] (a1) to[bend left=30] (a2);
  \draw[->,thick] (a2) to[bend left=30] (a1);
  \node[nz] (e1) at (2.35,0.75) {$\varepsilon$};
  \draw[->,densely dotted] (e1) -- (a2);
  \node[font=\small] at (0.75,-1.0) {swap};
  \begin{scope}[xshift=3.3cm]
    \node[unit] (b1) at (0,0)   {$U_1$};
    \node[unit] (b2) at (1.5,0) {$U_2$};
    \draw[->,thick] (b2) -- (b1);
    \draw[->,thick] (b1) edge[loop above] ();
    \draw[->,thick] (b2) edge[loop above] ();
    \node[nz] (e2) at (2.35,0.75) {$\varepsilon$};
    \draw[->,densely dotted] (e2) -- (b2);
    \node[font=\small] at (0.75,-1.0) {XOR};
  \end{scope}
\end{tikzpicture}\\[6pt]
{\small (a) Units and connections}
\end{minipage}\hfill
\begin{minipage}[b]{0.54\textwidth}\centering\small
\begin{tabular}{c@{\qquad}cc@{\qquad}cc@{\qquad}c}
\toprule
 & \multicolumn{2}{c}{swap\hspace*{2em}} & \multicolumn{2}{c}{XOR\hspace*{2em}} & \\
$s=u_1u_2$ & $u_1'$ & $u_2'$ & $u_1'$ & $u_2'$ & $\sigma(s)$\\
\midrule
00 & 0 & $\varepsilon$   & 0 & $\varepsilon$   & 00\\
01 & 1 & $\varepsilon$   & 1 & $1-\varepsilon$ & 01\\
10 & 0 & $1-\varepsilon$ & 1 & $\varepsilon$   & 11\\
11 & 1 & $1-\varepsilon$ & 0 & $1-\varepsilon$ & 10\\
\bottomrule
\end{tabular}\\[6pt]
(b) Probability that each unit is 1 next, and recoding~$\sigma$
\end{minipage}

\bigskip
\begin{tikzpicture}[st/.style={circle,draw,minimum size=8mm,inner sep=0pt,font=\small},
    ob/.style={st,fill=black!15}, >={Stealth[length=2mm]},
    every loop/.style={min distance=6mm,looseness=7}]
  \node[font=\small,anchor=east] at (-0.7,0) {swap};
  \node[st] (s00) at (0,0)   {00};
  \node[st] (s01) at (2,0)   {01};
  \node[ob] (s10) at (3.8,0) {10};
  \node[ob] (s11) at (5.8,0) {11};
  \draw[->] (s00) edge[loop above] ();
  \draw[->] (s11) edge[loop above] ();
  \draw[->] (s01) to[bend left=25] (s10);
  \draw[->] (s10) to[bend left=25] (s01);
  \node[font=\small,anchor=west] at (6.7,0) {$\phis(s)>0$ for all $s$ (Proposition~\ref{prop:pair})};
  \begin{scope}[yshift=-2.1cm]
    \node[font=\small,anchor=east] at (-0.7,0) {XOR};
    \node[st] (x00) at (0,0)   {00};
    \node[st] (x01) at (2,0)   {01};
    \node[ob] (x11) at (3.8,0) {11};
    \node[ob] (x10) at (5.8,0) {10};
    \draw[->] (x00) edge[loop below] ();
    \draw[->] (x10) edge[loop below] ();
    \draw[->] (x01) to[bend left=25] (x11);
    \draw[->] (x11) to[bend left=25] (x01);
    \node[font=\small,anchor=west] at (6.7,0) {$\phis(s)=0$ for all $s$ (pair)};
  \end{scope}
  \foreach \a/\b in {s00/x00, s01/x01, s10/x11, s11/x10}
    \draw[->,dashed,gray] (\a) -- (\b);
  \node[font=\small,gray] at (6.1,-1.05) {$\sigma$};
\end{tikzpicture}\\[2pt]
{\small (c) Most likely transitions (probability $1-\varepsilon$) and the recoding $\sigma$}
\caption{The minimal pair. (a)~Units and connections; only the second unit is noisy (dotted arrow).
(b)~Probability that each unit is 1 at the next step, and the recoding
$\sigma(u_1,u_2)=(u_1,u_1\oplus u_2)$. (c)~Each state moves along the solid arrow with probability
$1-\varepsilon$; otherwise the second bit of the successor is flipped (not drawn). The recoding (dashed)
places each state of the XOR below the state of the swap that it renames: the two graphs coincide, with
all their transition probabilities, and so does the output $u_1$ (1 at the shaded states). Yet the swap
is integrated as a whole and the XOR is not, although its second unit on its own is.}\label{fig:pair}
\end{figure}

\begin{proposition}\label{prop:pair}
\begin{enumerate}
\item Every deterministic system has $\phis(s)=0$ at every state~$s$.
\item For $0<\varepsilon<\frac12$ and every state~$s$, the noisy swap has
  $\phis(s)=\min\{(1-\varepsilon)\log_2(2(1-\varepsilon)),\,-\log_2(1-\varepsilon)\}>0$, and the noisy
  XOR has $\phis(s)=0$. For $\varepsilon=0.1$ the value is $\log_2\frac{10}{9}\approx0.152$ ibits.
\end{enumerate}
\end{proposition}

\begin{figure}[t]
\centering
\begin{tikzpicture}
\begin{axis}[width=0.66\textwidth, height=0.44\textwidth,
    xmin=0, xmax=0.5, ymin=-0.06, ymax=2.2,
    xlabel={noise level $\varepsilon$ on the second unit}, ylabel={ibits},
    xtick={0,0.1,0.2,0.3,0.4,0.5}, ytick={0,0.5,1,1.5,2},
    xticklabel style={/pgf/number format/fixed},
    tick label style={font=\footnotesize}, label style={font=\small},
    legend style={font=\footnotesize, draw=none, fill=white, fill opacity=0.85, text opacity=1,
      at={(0.99,0.99)}, anchor=north east, cells={anchor=west}, row sep=-1pt},
    domain=0.0005:0.4995, samples=160, no markers, clip=false]
  \fill[black!8] (axis cs:0.142857,-0.06) rectangle (axis cs:0.5,2.2);
  \addplot[black!55, thin] {(1-x)*log2(4*(1-x))};
  \addlegendentry{intrinsic specification}
  \addplot[black!55, thin, dashed] {-log2(1-x)};
  \addlegendentry{intrinsic differentiation}
  \addplot[black] {(1-x)*log2(2*(1-x))};
  \addlegendentry{integration across the minimum partition}
  \addplot[black, very thick] {min((1-x)*log2(2*(1-x)), -log2(1-x))};
  \addlegendentry{$\phis(s)$ of the swap (the minimum)}
  \addplot[black!35, line width=2pt] coordinates {(0,0) (0.5,0)};
  \addlegendentry{$\phis(s)$ of the XOR}
  \addplot[only marks, mark=o, mark size=1.8pt, mark options={fill=white, solid},
    samples at={0.01,0.05,0.1,0.2,0.3,0.4,0.45}] {min((1-x)*log2(2*(1-x)), -log2(1-x))};
  \draw[densely dotted] (axis cs:0.256,-0.06) -- (axis cs:0.256,0.4266);
  \node[font=\footnotesize, anchor=south] at (axis cs:0.256,0.47) {$\varepsilon\approx0.256$};
\end{axis}
\end{tikzpicture}
\caption{System integrated information $\phis(s)$ of the noisy swap (Figure~\ref{fig:pair}), the same at
every state~$s$, as a function of the noise level $\varepsilon$, computed as in Box~\ref{box:iit}. It is the smallest of three terms: the
intrinsic specification $(1-\varepsilon)\log_2(4(1-\varepsilon))$, the intrinsic differentiation
$-\log_2(1-\varepsilon)$, and the integration $(1-\varepsilon)\log_2(2(1-\varepsilon))$, which is what
is lost by cutting the connection $U_1\to U_2$. The first two do not depend on how the states are split
into units, so they are the same for the XOR; the third is $0$ for the XOR, which has no connection
$U_1\to U_2$ to cut. Below $\varepsilon\approx0.256$ the differentiation is the smallest term, and
$\phis$ vanishes as the noise vanishes. Circles: noise levels checked with PyPhi. The noisy 3-cycle has
the same $\phis$ (Proposition~\ref{prop:f3phi}); the shaded band marks the noise levels at which it has
certified twins without any complex, which include the maximum of $\phis$.}\label{fig:phieps}
\end{figure}
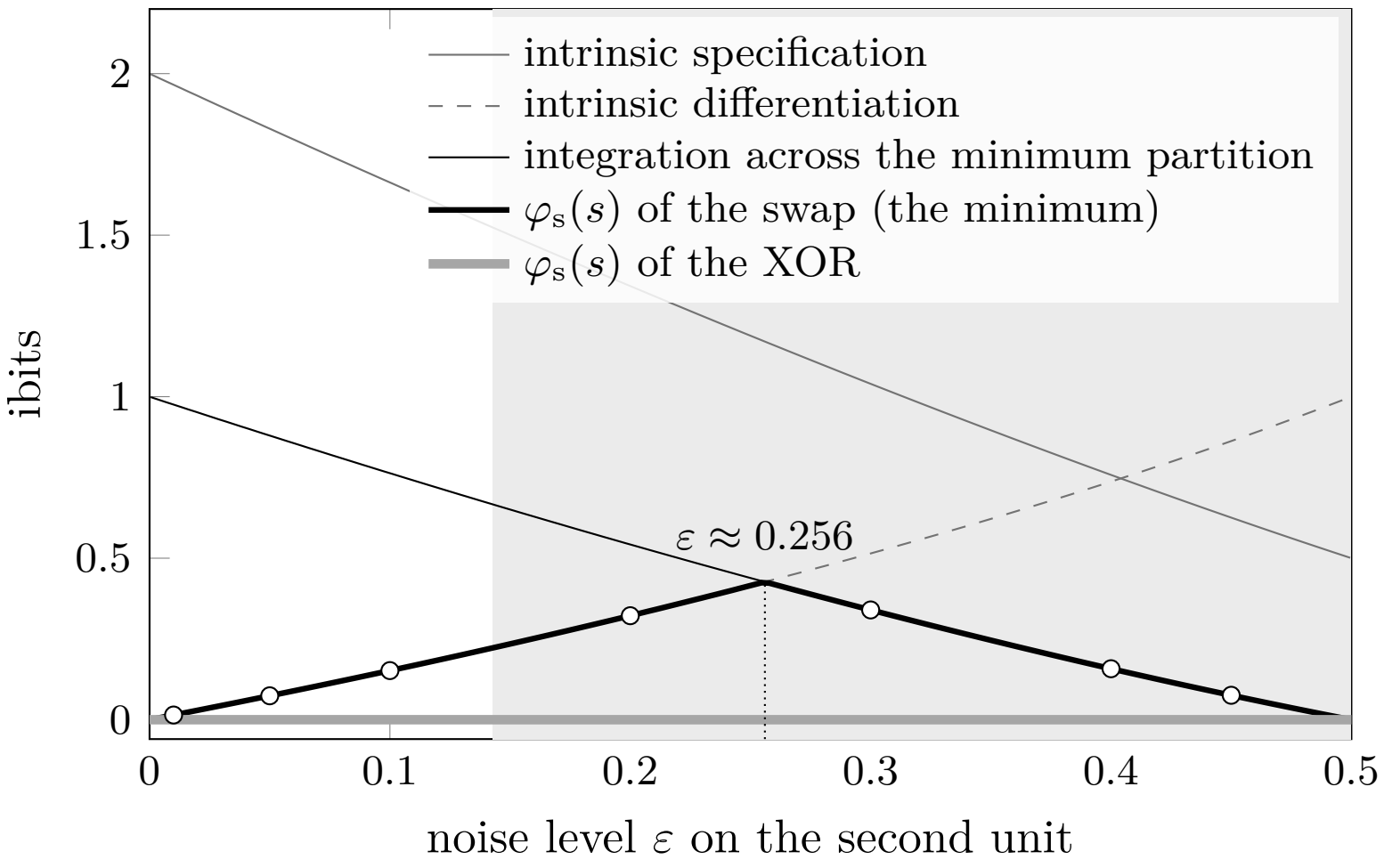

Box~\ref{box:iit} gives the calculation, and Figure~\ref{fig:phieps} plots it. The formula is the one
\citet[Eq.~27]{Mayner2026} derive for a single noisy COPY unit; for cycles in which every unit is
noisy, \citet[Eq.~43]{Tanabe2027} gives the general formula. It agrees with PyPhi at every noise level
we tried, from $0.01$ to $0.45$.

Why can two systems with the same transition probabilities, up to a recoding, differ in $\phis$?

\begin{proposition}\label{prop:recoding}
If a recoding turns one system of units into another, the two systems have, at corresponding states,
the same unconstrained probabilities, cause probabilities, intrinsic specification, specified cause and
effect, and intrinsic differentiation. They can differ only in the quantities that involve partitions.
\end{proposition}

The reason is that IIT evaluates causes against equal prior probabilities for all states, and a recoding
keeps them equal. Only the partitions see the difference, because they are defined on the units: the
swap has a connection $U_1\to U_2$ to cut, the XOR does not. Whatever separates a system from an
isomorphic twin is in the cuts. No description of a system's behaviour that is preserved by recodings,
however complete, can therefore tell whether the system is integrated. The same observation leads
\citet{Hanson2019} to ask that a theory of consciousness be invariant under isomorphisms.

The twin still has a complex, however: in the noisy XOR the second unit on its own, the noisy COPY gate
of Box~\ref{box:iit}, has the $\phis$ of the whole noisy swap (PyPhi: $0.152$ ibits at
$\varepsilon=0.1$, $0.340$ at $\varepsilon=0.3$), while the first unit and the XOR as a whole have
$\phis=0$, so the second unit is a monad.
What the recoding changes is the location of the complex and the size of its cause--effect structure,
not its system integrated information: at every state, $\Phi(s)$ is $3.05$ ibits for the swap and $1.53$
for the monad at $\varepsilon=0.1$, and $1.36$ and $0.68$ at $\varepsilon=0.3$, half at every noise level we tried, from
$0.05$ to $0.45$ (the
$\Phi$ of a monad is twice the integrated information of its only distinction when, as here, it has a
relation;
\citealp[Supplement, Claim~10]{Findlay2024}). Whether monads make sense in IIT is debated
\citep{Cea2025}; the 2026 version computes their $\phis$ as in Box~\ref{box:iit}. The existence results, the lower
bounds and the twins without any complex do not depend on how monads are treated; the claims that a twin
keeps or creates one do. For this pair,
removing the complex takes one more unit: all eight isomorphic feedforward twins of the noisy swap are the noisy XOR with its
units renamed or their values exchanged, so they keep its monad at every noise level; a twin with two units is
necessarily isomorphic (Supplementary Text~\ref{app:formal}), and Theorem~\ref{thm:affine} gives one
with three units and no complex.

\subsection{Renaming is not enough}\label{sec:renaming}

With noise, a recoding does not always give a system of units: after the renaming, the units must still
draw their next states independently of each other (Section~\ref{sec:setting}). The recoding $\sigma$
passes this test because the noise of the swap falls on a single unit of the XOR. But the minimal pair
has a deterministic unit, which \citet[p.~24]{Tononi2025} would not admit: they require every
elementary unit to have two states of non-zero probability and to specify its cause and effect, which
``rules out both full determinism and full indeterminism''. With independent noise of level
$\varepsilon$ on both units the swap meets the first condition. Its units have no loops, so
each of them specifies a cause and an effect in the other unit but not in itself; whether this meets the
second condition depends on how the condition is read. It is integrated: at $\varepsilon=0.1$ PyPhi gives, at
every state, $\phis(s)=0.304$ ibits, the value of the closed formula of \citet[Eq.~43]{Tanabe2027} for a
cycle of two noisy units, and $\Phi(s)=3.05$ ibits. Renaming no longer helps.

\begin{theorem}\label{thm:noiso}
Let a reversible system of binary units have independent noise on every unit, with levels strictly between
0 and $\frac12$. The only recodings that give again a system of independent units are permutations of the
units combined with flips. Hence a recurrent system of this kind has no isomorphic feedforward twin, and no
binary twin with the same number of units.
\end{theorem}

In words: when every unit is noisy, the only renamings of the states that keep the units independent
are relabellings of the units and of their values, and these do not change which unit depends on which.
Independent noise leaves a signature on the transition probabilities from which the units can be read
off. The proof is in Supplementary Text~\ref{app:new}. Removing the complex of such a system takes additional units.

With a single noisy unit renaming can do more: of 872 classes, up to symmetry, of three-unit dynamics of order a power of~2, 336 keep
an isomorphic twin when one unit is noisy, and some of these twins have no complex at any state, because
they move the noise from unit to unit, as long as the background is averaged on the cause side
(Supplementary Text~\ref{app:census}).

\subsection{Adding units can be enough}\label{sec:adding}

Additional units make room for a device that renaming lacks.

\begin{proposition}[pre-sampling]\label{prop:flag}
Let $N$ be a random process on strings of $m$ bits in which each step chooses at random, with fixed
probabilities, one map from a list of maps that are triangular for the same ranking of the bits, and
applies it. Let $M$ be a Markov chain in which every state can be entered (reached from some state with
positive probability). If a map $h$ is a lumping of $N$ onto $M$ that covers every state of $M$, then $M$
has a binary feedforward twin without any complex. Noise units of lowest rank draw the map one step
ahead, and $m$ memory units apply it, without any randomness of their own.
\end{proposition}

In words: if the system can be simulated by picking at random one of several feedforward update rules,
the picking can be done by coins one step ahead, and the rest of the twin is deterministic. The readout is $h$ applied to the memory after the move that is
already drawn. Pre-sampling is the device of \citet[Claim~2, Cor.~1]{Maler1995}, after \citet[Ch.~I, Lemma~3.1]{Paz1971}
\citep[see also][]{Bacon1964,Gelenbe1970}; the proposition adds the condition under which the
deterministic part can be made of binary units in a feedforward arrangement. The condition is also
necessary: every twin, with its units listed by rank, is a process of this kind
(Supplementary Text~\ref{app:presampling}). No set of two or more units of the twin is integrated
(Lemma~\ref{lem:corSC}), and in the 2026 version no single unit either. A noise unit depends on
nothing, so its current state says nothing about its next one (its specification is $0$). A memory unit,
with the other units held in their current state, is updated deterministically (its differentiation
is~$0$).

Pre-sampling applies when the noisy steps are triangular in a common code. The flips of the noisy units
then act like inputs, and the criterion for machines of Section~\ref{sec:inputs} decides whether such a code exists, not
whether a twin exists: the noisy 3-cycle fails it and has twins (Section~\ref{sec:price}).

\begin{theorem}\label{thm:affine}
Let a reversible system of $n$ binary units have independent noise on $k$ of them, with levels strictly
between 0 and~$\frac12$. If the skeleton and the flips of the noisy units generate a group whose order is
a power of~2, the system has a binary feedforward twin with $n+k$ units and, in the 2026 version of IIT,
no complex, at every noise level. This holds in particular for a \emph{noisy linear network}, in which
each unit computes the exclusive or of a fixed set of units, possibly negated ($x'=Ax\oplus c\oplus\xi$
with arithmetic modulo~2 and $A$ invertible), whose skeleton has order a power of~2.
\end{theorem}

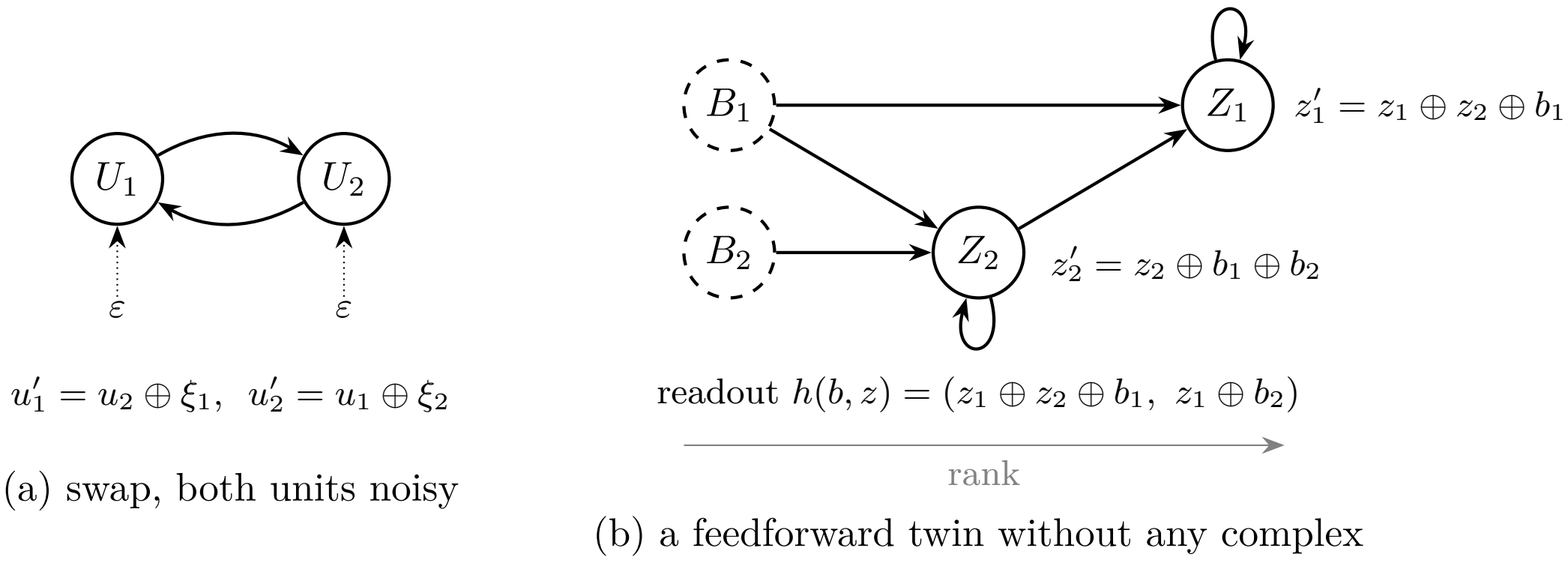
\begin{figure}[t]
\centering
\begin{tikzpicture}[unit/.style={circle,draw,thick,minimum size=8mm,inner sep=0pt,font=\small},
    coin/.style={circle,draw,thick,dashed,minimum size=8mm,inner sep=0pt,font=\small},
    nz/.style={font=\footnotesize,inner sep=1pt},
    lab/.style={font=\footnotesize,align=center},
    >={Stealth[length=2mm]}, every loop/.style={min distance=6mm,looseness=7}]
  \node[unit] (u1) at (0,0)   {$U_1$};
  \node[unit] (u2) at (2.0,0) {$U_2$};
  \draw[->,thick] (u1) to[bend left=30] (u2);
  \draw[->,thick] (u2) to[bend left=30] (u1);
  \node[nz] (e1) at (0,-1.15) {$\varepsilon$};
  \node[nz] (e2) at (2.0,-1.15) {$\varepsilon$};
  \draw[->,densely dotted] (e1) -- (u1);
  \draw[->,densely dotted] (e2) -- (u2);
  \node[lab] at (1.0,-1.9) {$u_1'=u_2\oplus\xi_1$, \ $u_2'=u_1\oplus\xi_2$};
  \node[font=\small] at (1.0,-2.75) {(a) swap, both units noisy};
  \begin{scope}[xshift=5.4cm]
    \node[coin] (b1) at (0,0.65)  {$B_1$};
    \node[coin] (b2) at (0,-0.65) {$B_2$};
    \node[unit] (z2) at (2.2,-0.65) {$Z_2$};
    \node[unit] (z1) at (4.4,0.65)  {$Z_1$};
    \draw[->,thick] (z2) edge[loop below] ();
    \draw[->,thick] (z1) edge[loop above] ();
    \draw[->,thick] (b1) -- (z1);
    \draw[->,thick] (b1) -- (z2);
    \draw[->,thick] (b2) -- (z2);
    \draw[->,thick] (z2) -- (z1);
    \node[lab,anchor=west] at (2.7,-0.75) {$z_2'=z_2\oplus b_1\oplus b_2$};
    \node[lab,anchor=west] at (4.85,0.65) {$z_1'=z_1\oplus z_2\oplus b_1$};
    \node[lab] at (2.2,-1.9) {readout $h(b,z)=(z_1\oplus z_2\oplus b_1,\ z_1\oplus b_2)$};
    \draw[->,gray] (-0.4,-2.35) -- node[below,font=\footnotesize] {rank} (4.9,-2.35);
    \node[font=\small] at (2.2,-3.15) {(b) a feedforward twin without any complex};
  \end{scope}
\end{tikzpicture}
\caption{An integrated system and a feedforward twin without any complex. (a)~The swap with independent
noise of level $\varepsilon$ on both units is recurrent and integrated ($\phis(s)=0.304$ ibits at every
state, for $\varepsilon=0.1$). (b)~Its twin has four units. The coins $B_1,B_2$ (dashed) come up~1 with
probability $\varepsilon$ and depend on nothing; the memory units $Z_2,Z_1$ are updated without any
randomness of their own. Arrows between different units only go from lower to higher rank. Read through
the fixed map $h$, the twin passes through the states of the swap with the same probabilities at every
step (Theorem~\ref{thm:affine}). No set of its units, single or larger, is a complex
(Proposition~\ref{prop:flag}).}\label{fig:twin4}
\end{figure}

In words: one recoding of the states makes the skeleton and every flip feedforward at once, so each noisy
step is a feedforward update selected by the flips; coins that draw the flips one step ahead, and one
memory unit per unit of the system, give the twin, whatever the noise (Supplementary
Text~\ref{app:new}). In a linear network the skeleton and the flips lie in the group of maps
$x\mapsto A^jx\oplus v$, whose order is a power of~2 when the skeleton has order a power of~2. Networks of
COPY, NOT and XOR gates are linear; the swap is one of them, with a skeleton of order~2. So is the noisy
3-cycle ($u_1'=u_2$, $u_2'=u_1\oplus u_2\oplus1\oplus\xi$), but its skeleton has order~3, and it is
treated in Section~\ref{sec:price}. For the swap with noise on both units the twin has four units
(Figure~\ref{fig:twin4}): an integrated system, with all its units noisy, and a feedforward system
without any complex that passes through the same states with the same probabilities. \citet{Aaronson2014} used linear maps, among other examples, to argue that integrated information can
be large in systems that, in his view, are not conscious.

The criterion also covers networks of threshold units: a network of three noisy threshold units,
each reading all three, has a twin of six units without any complex,
whereas at $\varepsilon=0.1$ the whole network is a complex at half of its states, with
$\phis(s)=0.456$ ibits (Supplementary Text~\ref{app:new}); 896 non-linear dynamics of three noisy units
meet the criterion. The units of these twins are deterministic or fully random, the two cases that
Tononi and Boly exclude (Section~\ref{sec:discussion}).

\subsection{The price of determinism with binary units}\label{sec:price}

When the skeleton has a cycle whose length is not a power of~2, twins are harder to come by. Without
noise there are none at all; this is classical \citep{Kaloujnine1948,Hartmanis1962,Krohn1965,GolesSalinas2008}.

\begin{theorem}[deterministic criterion]\label{thm:det}
Let $f$ be a reversible deterministic dynamics.
\begin{enumerate}
\item If $f$ acts on $n$ binary units, it has an isomorphic feedforward twin if and only if its order is a
  power of~2. If its order divides $2^K$, a binary counter of $K$ bits with $n$ storage bits is also a
  deterministic feedforward twin.
\item If a binary feedforward system of any size, deterministic or stochastic, has a lumping onto $f$
  that covers every state, then the order of $f$ is a power of~2.
\end{enumerate}
\end{theorem}

By a classical argument on the Sylow subgroups of the symmetric group \citep{Kaloujnine1948,Maubach2011},
every permutation whose order is a power of~2 becomes a feedforward dynamics after a recoding
(Supplementary Text~\ref{app:sylow}). The criterion explains the
published examples: the 8-cycles of \citet[Sect.~3.1, Fig.~6]{Albantakis2019}, of \citet{Hanson2021} and of
\citet[Fig.~8]{Albantakis2023} have order~8 (the feedforward system of the latter counts in binary), the
16-cycle of \citet[Fig.~11]{Balduzzi2008} has order~16, and
the swap has order~2. Part~2 rests on a fact about triangular maps.

\begin{lemma}[{\citealp[Prop.~1]{GolesSalinas2008}}]\label{lem:period}
Every periodic orbit of a binary triangular map, bijective or not, has a length that is a power of~2.
\end{lemma}

Each further unit can at most double the period: once the units of lower rank run along a periodic
orbit of length $2^m$, the next unit, observed after each full period, is updated by a map of $\{0,1\}$
to itself, which on a periodic orbit permutes the values visited, so it returns to its initial value after one or two periods
\citep[see also][]{Richard2008,Klimov2003}. For part~2, choose, for each unit and each state of its
inputs, one next value of positive probability. This gives a triangular map $g$, and every move from
$v$ to $g(v)$ has positive probability, because the units draw their values independently; so $h(g(v))=f(h(v))$ for every $v$. Given a state $w$, take $v$ with
$h(v)=w$, which exists because $h$ covers every state; for large $t$, $g^t(v)$ lies on a periodic orbit of
length $2^j$ (Lemma~\ref{lem:period}), so $f^{2^j}$ fixes $f^t(w)$ and therefore, $f$ being a bijection,
also $w$. For the 3-cycle $f_3$ ($00\to01\to10\to00$, $11\to11$) the argument
excludes even lumpings that do not cover every state, as soon as their image meets the 3-cycle. The claim that recurrent systems can be implemented feedforward, which
\citet[p.~37]{Albantakis2023} and \citet{Hanson2019} base on the Krohn--Rhodes theory of cascades
\citep{Krohn1965}, holds with components of more than two states; with binary units it fails, because a
cascade that realises a 3-cycle needs a component that can itself count to three. \citet{Mayeux2026b,Mayeux2026c}
also questions this claim, with deterministic systems integrated in the 2023 formulation: a 3-cycle on two
units and, for every number of units, a system of order~2, which has a twin of its own size.

With noise the obstruction becomes quantitative. In the next theorem the map $F$ plays the role of the
skeleton, and $\varepsilon$ bounds the probability of leaving it.

\begin{theorem}\label{thm:tradeoff}
Let $M$ be a Markov chain and $F$ a map such that $M$ moves from each state $x$ to $F(x)$ with
probability at least $1-\varepsilon$, and suppose that $F$ has a cycle whose length is not a power
of~2. If a binary feedforward system with $m$ units, deterministic or stochastic, has a lumping onto $M$
that covers every state, then $2^{m-1}\varepsilon\ge1$, that is, $m\ge\log_2(1/\varepsilon)+1$.
\end{theorem}

\begin{proof}
Let $h$ be the lumping and $C$ the cycle of $F$, and say that a map $g$ \emph{fails} at $v$ if
$h(g(v))\ne F(h(v))$. First, every triangular map fails at some $v$ with $h(v)$ on $C$. Otherwise the
states $v$ with $h(v)\in C$, of which there is at least one because $h$ covers every state, would be
closed under $g$; as in Theorem~\ref{thm:det}, by Lemma~\ref{lem:period} the orbit of such a $v$ ends in
a periodic orbit whose length is a power of~2, and $h$ maps it onto $C$, whose length would then divide a
power of~2. Second, let $U$ be the unit of lowest rank. For one of its values $b$, every triangular map
fails at some $v$ with $v_U=b$ and $h(v)\in C$. Otherwise there would be triangular maps $g_0$ and $g_1$
with no such failure for $b=0$ and $b=1$ respectively; the map that applies $g_{v_U}$ at each state $v$
would then be triangular, because every unit may depend on $U$, and it would fail nowhere on $C$. Now
draw all the randomness of a step in advance: draw the next value of each unit independently for each
state of its inputs. This gives a random triangular map $g$ whose value at each state $v$ has exactly
the distribution of the next state, so $h(g(v))$ is distributed as the next state of $M$ after $h(v)$,
and $g$ fails at each $v$ with probability at most $\varepsilon$. Since it fails at least once among the
at most $2^{m-1}$ states with $v_U=b$, the union bound gives $2^{m-1}\varepsilon\ge1$.
\end{proof}

The bound applies to the whole system, noise units included, and $F$ need not be reversible. It is
robust: if the lumping holds only up to a total variation distance $\delta$ at each step, the same proof
gives $2^{m-1}(\varepsilon+\delta)\ge1$; and if a part of the system that receives no arrows from the rest
follows a skeleton with such a cycle, $\varepsilon$ can be taken to be the deviation probability of that
part alone (Supplementary Text~\ref{app:new}). For noisy systems of units it reads as follows.

\begin{corollary}\label{cor:skeleton}
Let a reversible system of $n$ binary units have independent noise of level $\varepsilon_i$ on unit~$i$
($\varepsilon_i=0$ for a unit without noise), and a skeleton whose order is not a power of~2. Every binary feedforward twin has at least
$\log_2(1/\varepsilon)+1$ units, where $\varepsilon=1-\prod_i(1-\varepsilon_i)$ is the probability that
some unit flips.
\end{corollary}

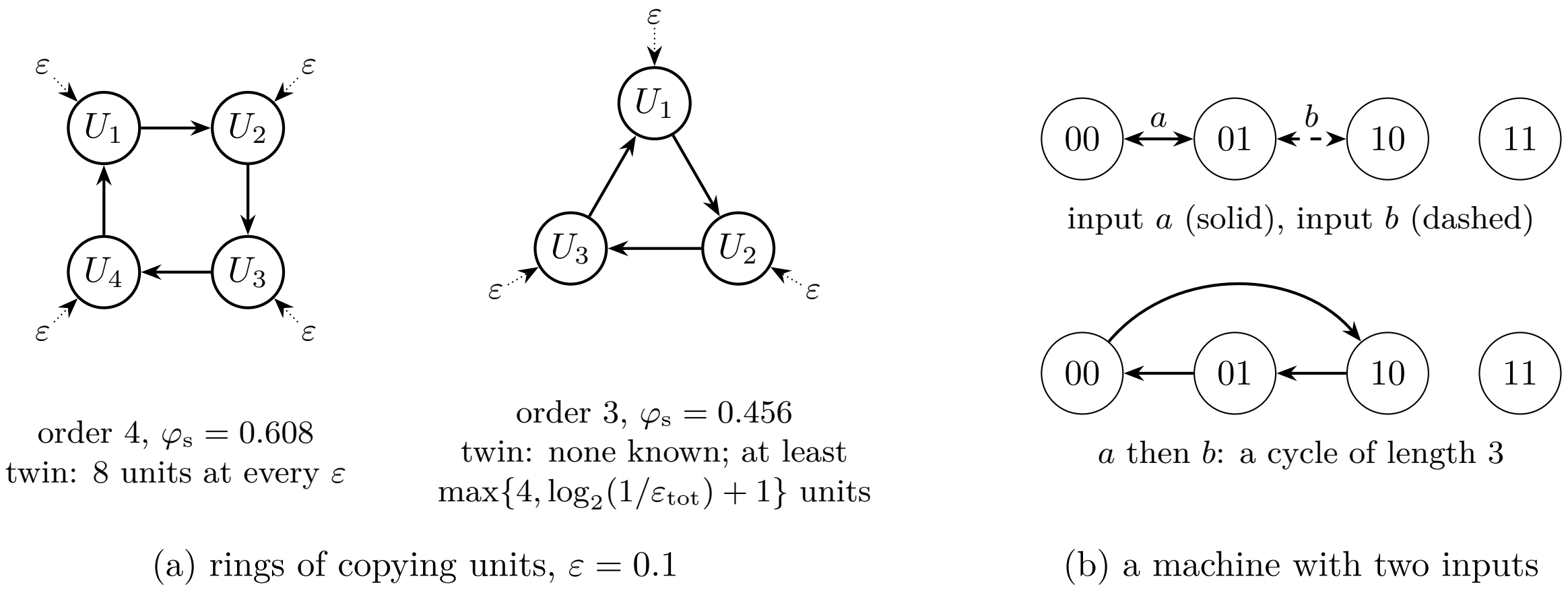
\begin{figure}[t]
\centering
\begin{tikzpicture}[unit/.style={circle,draw,thick,minimum size=7mm,inner sep=0pt,font=\small},
    st/.style={circle,draw,minimum size=8mm,inner sep=0pt,font=\small},
    nz/.style={font=\footnotesize,inner sep=1pt},
    lab/.style={font=\footnotesize,align=center},
    >={Stealth[length=2mm]}]
  \foreach \i/\a in {1/135,2/45,3/-45,4/-135} {
    \node[unit] (p\i) at (\a:1.0) {$U_{\i}$};
    \node[nz] (e\i) at (\a:1.85) {$\varepsilon$};
    \draw[->,densely dotted] (e\i) -- (p\i);
  }
  \draw[->,thick] (p1) -- (p2);
  \draw[->,thick] (p2) -- (p3);
  \draw[->,thick] (p3) -- (p4);
  \draw[->,thick] (p4) -- (p1);
  \node[lab] at (0,-2.5) {order 4, $\phis=0.608$\\twin: 8 units at every $\varepsilon$};
  \begin{scope}[xshift=4.7cm]
    \foreach \i/\a in {1/90,2/-30,3/210} {
      \node[unit] (q\i) at (\a:0.95) {$U_{\i}$};
      \node[nz] (d\i) at (\a:1.8) {$\varepsilon$};
      \draw[->,densely dotted] (d\i) -- (q\i);
    }
    \draw[->,thick] (q1) -- (q2);
    \draw[->,thick] (q2) -- (q3);
    \draw[->,thick] (q3) -- (q1);
    \node[lab] at (0,-2.5) {order 3, $\phis=0.456$\\twin: none known; at least\\$\max\{4,\log_2(1/\varepsilon_{\mathrm{tot}})+1\}$ units};
  \end{scope}
  \node[font=\small] at (2.35,-3.6) {(a) rings of copying units, $\varepsilon=0.1$};
  \begin{scope}[xshift=8.9cm,yshift=0.6cm]
    \node[st] (m00) at (0,0)   {00};
    \node[st] (m01) at (1.5,0) {01};
    \node[st] (m10) at (3.0,0) {10};
    \node[st] (m11) at (4.3,0) {11};
    \draw[<->,thick] (m00) -- node[above=2pt,nz] {$a$} (m01);
    \draw[<->,thick,dashed] (m01) -- node[above=2pt,nz] {$b$} (m10);
    \node[lab] at (2.15,-0.8) {input $a$ (solid), input $b$ (dashed)};
    \node[st] (c00) at (0,-2.3)   {00};
    \node[st] (c01) at (1.5,-2.3) {01};
    \node[st] (c10) at (3.0,-2.3) {10};
    \node[st] (c11) at (4.3,-2.3) {11};
    \draw[->,thick] (c00) to[bend left=50] (c10);
    \draw[->,thick] (c10) -- (c01);
    \draw[->,thick] (c01) -- (c00);
    \node[lab] at (2.15,-3.1) {$a$ then $b$: a cycle of length 3};
    \node[font=\small] at (2.15,-4.2) {(b) a machine with two inputs};
  \end{scope}
\end{tikzpicture}
\caption{The cycles of the skeleton decide whether the price stays bounded as the noise vanishes. (a)~Two rings of
units, each copying the previous one, with noise $\varepsilon$ on every unit. At $\varepsilon=0.1$ the
ring of four is the more integrated ($\phis(s)=0.608$ against $0.456$ ibits, at every state), and it has
a feedforward twin of eight units at every noise level, because its skeleton has order~4
(Theorem~\ref{thm:affine}). No twin of the ring of three, whose skeleton has order~3, is known; every
twin has more than three units (Theorem~\ref{thm:noiso}) and at least
$\log_2(1/\varepsilon_{\mathrm{tot}})+1$ units, where $\varepsilon_{\mathrm{tot}}=1-(1-\varepsilon)^3$
(Theorem~\ref{thm:tradeoff}). (b)~A machine with two inputs on the
states of two binary units. Input $a$ exchanges $00$ and $01$; input $b$ is the swap; both leave $11$
fixed. Each alone has an isomorphic feedforward twin. Applied in turn, $a$ then $b$, they move
$00\to10\to01\to00$, a cycle of length~3, so no binary feedforward system follows the machine under
every input sequence (Theorem~\ref{thm:machines}).}\label{fig:rings}
\end{figure}

A permutation whose order is not a power of~2 has a cycle whose length is not, so
Theorem~\ref{thm:tradeoff} applies. With Theorem~\ref{thm:affine}, this shows that for noisy linear
networks the skeleton alone decides whether the price stays bounded as the noise vanishes
(Figure~\ref{fig:rings}a).
With noise $\varepsilon$ on every unit, a ring of four units, each copying the previous one, has a twin
of eight units at every noise level (written out in Supplementary Text~\ref{app:new}), although at $\varepsilon=0.1$ it is the more integrated of the two
rings: $\phis(s)=0.608$ ibits at every state, against $0.456$ for a ring of three
\citep[Eq.~43]{Tanabe2027}, in both cases the differentiation $-n\log_2(1-\varepsilon)$ of a ring of
$n$ units. (Rings of copying units appear in \citealp[Fig.~18]{Oizumi2014}, without
noise, and in \citealp[Fig.~6C]{Albantakis2023}, with indeterminism; the noisy ring of three is in
\citealp[Fig.~1a]{Tanabe2027}.) For the ring of three the bound bites
only at very low noise: it asks for more than the four units that Theorem~\ref{thm:noiso} already requires only
below $\varepsilon\approx0.044$, and for more than the eight units of the other ring only below
$\varepsilon\approx0.0026$, where $\phis\approx0.011$ ibits. Whether the ring of three has a twin at any noise
level is open.

\paragraph{Determinism and integration.} The bound is large only when $\varepsilon$ is small, and there
integration is small too.
\begin{lemma}\label{lem:phibound}
Let a set $A$ of $k$ binary units, with the other units held in their current state, make the move that
a map $F$ prescribes with probability at least $1-\varepsilon_A$. Then
$\phis(A,s)\le\max\{-\log_2(1-\varepsilon_A),\ k\varepsilon_A\}$ at every state~$s$.
\end{lemma}
For instance, $\varepsilon_A=\varepsilon$ if
the whole system follows $F$ with probability at least $1-\varepsilon$.
 The proof is in Supplementary Text~\ref{app:new}. The lower bound of Theorem~\ref{thm:tradeoff} exceeds $m$ units only if
$\varepsilon<2^{-(m-1)}$, and then every set of $k$ units has $\phis$ below
$\max\{-\log_2(1-2^{-(m-1)}),k2^{-(m-1)}\}$: the bound asks for large twins only of systems that the 2026
version counts as barely integrated, at the grain considered. When the bound comes from a part that
receives no arrows from the rest, this holds for every set of units that meets that part: inside it,
with the $\varepsilon$ of the part, and a set that straddles it has $\phis=0$ by Lemma~\ref{lem:corSC};
the rest of the system is not constrained. The bound is not a function of integration, though: the
noisy 3-cycle, which has the $\phis$ of the noisy swap at every state (Supplementary
Proposition~\ref{prop:f3phi}), has $\phis\approx0.152$ ibits both at $\varepsilon=0.1$ and at
$\varepsilon\approx0.40$, yet Theorem~\ref{thm:tradeoff} asks for at least 5
units in the first case and 3 in the second.

\begin{figure}[t]
\centering
\begin{tikzpicture}
\begin{axis}[width=0.6\textwidth, height=0.47\textwidth,
    xmin=0, xmax=8.4, ymin=0, ymax=10.4,
    xlabel={noise level $\varepsilon$ (logarithmic scale)}, ylabel={memory units $m$},
    xtick={1,2,3,4,5,6,7,8},
    xticklabels={$\frac12$,$\frac14$,$\frac18$,$\frac1{16}$,$\frac1{32}$,$\frac1{64}$,$\frac1{128}$,$\frac1{256}$},
    ytick={1,2,3,4,5,6,7,8,9,10},
    tick label style={font=\footnotesize}, label style={font=\small},
    legend style={font=\footnotesize, draw=none, at={(1.03,1.0)}, anchor=north west,
      cells={anchor=west}, row sep=-1pt},
    clip=false]
  \fill[black!12] (axis cs:0,0) -- (axis cs:8.4,0) -- (axis cs:8.4,9.4) -- (axis cs:0,1) -- cycle;
  \addplot[black, thin, domain=0:8.4, samples=2, forget plot] {x+1};
  \addplot[black, dashed, domain=0:7.4, samples=2, forget plot] {x+3};
  \addplot[black, very thick, forget plot] coordinates {(0,3) (2,3)};
  \addplot[black, very thick, forget plot] coordinates {(2,5) (4,5)};
  \addplot[black, very thick, forget plot] coordinates {(4,7) (6,7)};
  \addplot[black, very thick, forget plot] coordinates {(6,9) (8,9)};
  \foreach \x/\a/\b in {2/3/5,4/5/7,6/7/9}
    \edef\temp{\noexpand\draw[black, densely dotted] (axis cs:\x,\a) -- (axis cs:\x,\b);}\temp
  \addplot[only marks, mark=*, mark size=2.2pt, forget plot] coordinates {(2,3) (3,4) (4,5)};
  \addplot[only marks, mark=square*, mark size=2.2pt, forget plot] coordinates {(2,4) (2.807,5)};
  \addlegendimage{black, thin}
  \addlegendentry{lower bound $m=\log_2(1/\varepsilon)+1$}
  \addlegendimage{black, dashed}
  \addlegendentry{$m=\log_2(1/\varepsilon)+3$}
  \addlegendimage{black, very thick}
  \addlegendentry{construction for $\mathbb Z_3$}
  \addlegendimage{only marks, mark=*, mark size=2.2pt}
  \addlegendentry{rotation of $\mathbb Z_3$}
  \addlegendimage{only marks, mark=square*, mark size=2.2pt}
  \addlegendentry{noisy 3-cycle}
  \node[font=\footnotesize, anchor=west] at (axis cs:2.95,5.4) {$\varepsilon=\frac17$};
  \node[font=\footnotesize, align=center] at (axis cs:6.2,2.2) {no twin\\(Theorem~\ref{thm:tradeoff})};
  \draw[->, gray] (axis cs:8.5,3) -- (axis cs:9.2,3)
    node[font=\footnotesize, right, align=left, black] {$\varepsilon\to0$: no binary\\twin of any size};
\end{axis}
\end{tikzpicture}
\caption{The price of a twin: memory units against noise. The vertical axis counts the memory units of
a pre-sampled twin (Proposition~\ref{prop:flag}), without its noise units. The noise level decreases to
the right: each tick halves $\varepsilon$. In the shaded region below the line $m=\log_2(1/\varepsilon)+1$ no twin exists
(Theorem~\ref{thm:tradeoff}; the bound holds for the memory units as well as for all units,
Supplementary Text~\ref{app:presampling}). The staircase is the construction of Supplementary
Theorem~\ref{thm:z3} for the rotation of $\mathbb Z_3$: $m$ memory units, $m$ odd and at least 3,
suffice when $\varepsilon\ge2^{-(m-1)}$. The marks give the smallest $\varepsilon$ for which $m$ memory
units are known to suffice, with twins certified at that noise level: $\frac14$, $\frac18$,
$\frac1{16}$ for $m=3,4,5$ for the rotation (circles; Supplementary Theorem~\ref{thm:z3} for $m=3,5$ and
Supplementary Proposition~\ref{prop:certified} for $m=4$; they lie on the lower bound, which is
therefore attained for $m=3,4,5$) and $\frac14$, $\frac17$ for $m=4,5$ for the
noisy 3-cycle (squares; Supplementary Proposition~\ref{prop:certified}). Without noise there is no twin
at all (Theorem~\ref{thm:det}).}\label{fig:tradeoff}
\end{figure}
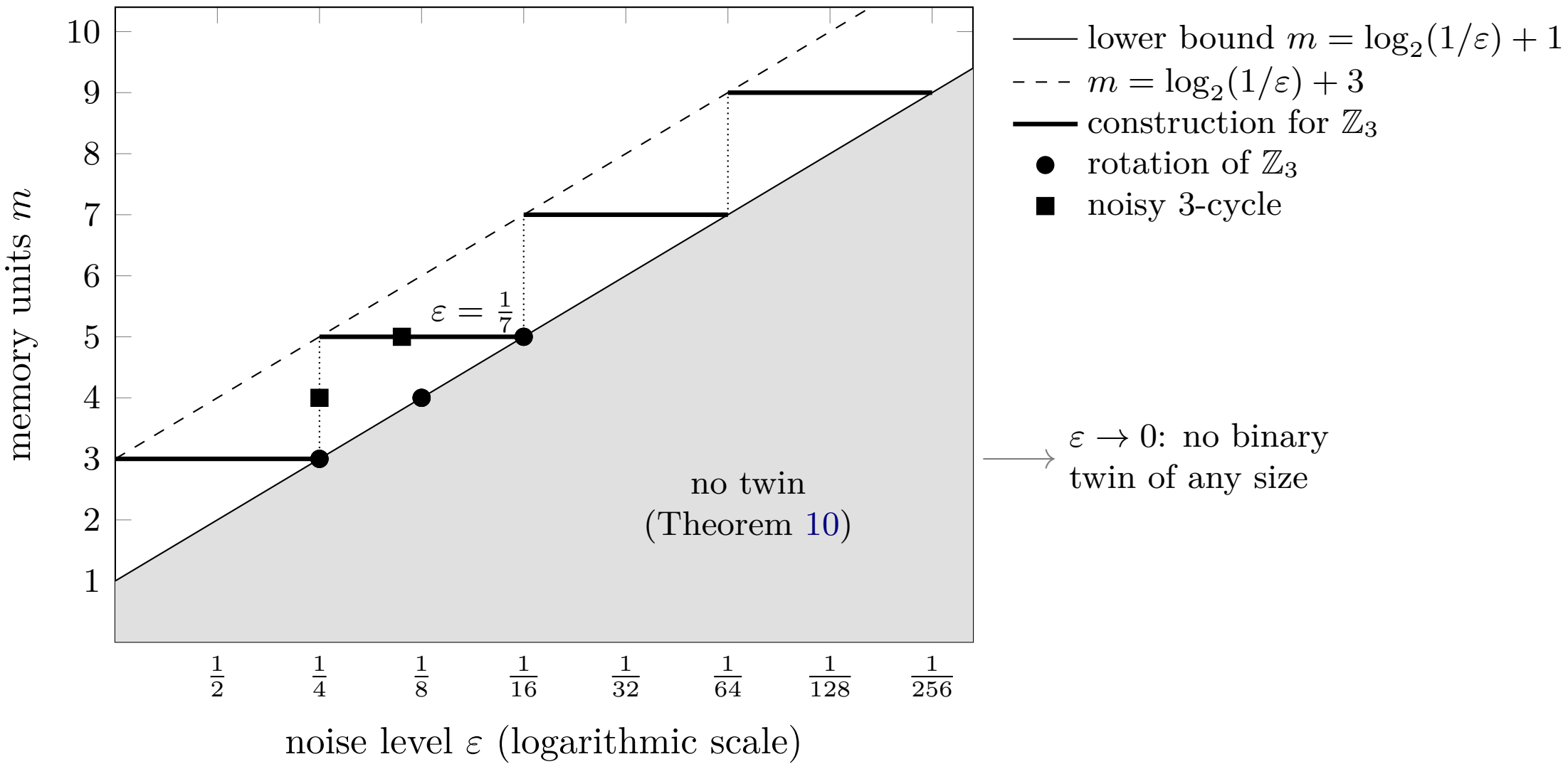

\paragraph{Upper bounds.} They are known only in special cases (Figure~\ref{fig:tradeoff}).
The noisy 3-cycle, the skeleton $f_3$ with noise on its second unit, is integrated although its skeleton
has no binary twin of any size. At $\varepsilon\approx0.256$, where it is most integrated, the bound asks for
three units, one more than it has. In general, no noisy system of two
binary units whose skeleton has a cycle of length not a power of~2 has an isomorphic twin when its
probability $\varepsilon$ of leaving the skeleton is below~$\frac12$: such a twin has two units, and
Theorem~\ref{thm:tradeoff} requires $2\varepsilon\ge1$. Larger twins exist, though: exact certificates give the noisy 3-cycle twins without any complex for every
$\varepsilon\in[\frac17,\frac12)$ (Supplementary Proposition~\ref{prop:certified}): noise makes twins
possible where the skeleton has none. For the rotation of three states, which moves from $a$ to $a+1$
modulo~3 or stays with probability $\varepsilon$, the bound is tight up to a factor of two:
$2\log_2(1/\varepsilon)+6$ units suffice (Supplementary Theorem~\ref{thm:z3}); counted in memory
units, the bound is attained, since the thresholds certified for the rotation with three, four and five
memory units lie on it (Figure~\ref{fig:tradeoff}). Whether it is tight in
general is open (Supplementary Texts~\ref{app:cycle3} and~\ref{app:propagation}).

\subsection{Varying inputs}\label{sec:inputs}

With inputs that change from step to step, twins are harder to come by. On two binary units, let input
$a$ exchange $00$ and $01$, a feedforward update, and input $b$ be the swap (Figure~\ref{fig:rings}b).
Each input alone has an isomorphic feedforward twin, but applied in turn they move $00\to10\to01\to00$, a
cycle of length~3.

\begin{theorem}\label{thm:machines}
Let a machine on binary units act on its states by a permutation $f_i$ for each input value~$i$. A twin
of it is a single binary feedforward system, deterministic or stochastic and of any size, whose units may
also read the input and whose map $h$ is a lumping onto the machine under every input. The machine has a
twin if and only if the $f_i$ generate a group whose order is a power of~2; it then has an isomorphic
one. If the machine is noisy, leaving $f_i$ with probability at most $\varepsilon$ at each step, and the
shortest input word whose composed dynamics has a cycle of length not a power of~2 has length $l$, every
twin has at least $\log_2(1/(l\varepsilon))+1$ units.
\end{theorem}

In words: a twin must follow every sequence of inputs, so the criteria above apply to every composition
of input maps at once (proof in Supplementary Text~\ref{app:new}; without noise the criterion is
classical, \citealp{Kaloujnine1948,GolesSalinas2008}; \citealp[Cor.~4.1(II) with $p=2$]{Krohn1965}). In the example, $a$ and $b$ generate
all permutations of three states, so the machine has no binary feedforward twin of any size, and with
noise every twin needs at least $\log_2(1/\varepsilon)$ units; under input $b$ with noise the machine
is the integrated noisy swap.

Interventions that flip units are inputs of this kind. Let an experimenter flip either unit of the
noisy swap at will.
The swap and the two flips generate a group of eight permutations, and one recoding serves all three:
with $\sigma$ of Figure~\ref{fig:pair}, the swap becomes the XOR, ``flip $U_2$'' flips the second unit
of the XOR, and ``flip $U_1$'' flips both of its units, all of them triangular for the ranking in which
the second unit comes first. The XOR follows the swap under every sequence of flips, and no record of
inputs and state transitions separates the two systems. This holds for interventions that permute the
states. Clamping a unit to a value, the intervention through which IIT defines its transition
probabilities, is not a permutation, and Theorem~\ref{thm:machines} does not cover it: no recoding makes
the swap and ``set $U_1$ to 0'' triangular for a common ranking (an exhaustive check of the 24
recodings), so a twin that also follows clamping needs additional units. One suffices:
three deterministic units, one of which records whether the roles of the other two are exchanged, follow
the swap and all four clampings (Supplementary Text~\ref{app:new}); in this twin, clamping $U_1$ acts on all
three units.

\section{Discussion}\label{sec:discussion}

Is there more to consciousness than computation? For IIT, the answer depends on what a computation is.
If a computation is a structure of transitions between the states of a whole system, with their
probabilities, then IIT asks for more: a system and its twin have the same structure once the twin's
states are grouped, exactly, step by step and for unlimited time, and yet differ in whether and where
they are integrated. If a computation
also includes how the states are divided among components and which component depends on which, as in
the combinatorial-state automata of \citet{Chalmers2011}, then at a fixed grain $\phis$ is a function of
the computation. What IIT adds then lies elsewhere: in its claim that only physical units, and not the
units that a physical system simulates, enter the calculation \citep{Findlay2024}. Our results locate
the first difference and say what it costs to exploit it; they do not bear on the second.

\paragraph{What twins compute.} A lumping is the kind of mapping under which a physical system implements
an automaton (Section~\ref{sec:setting}), so a twin implements the same probabilistic automaton as the
original system, with all its transition probabilities. A recoding that mixes the components, as
$\sigma$ does, is an isomorphism of finite-state automata but not of combinatorial-state automata;
\citet{Hanson2021} apply this distinction to a deterministic pair of circuits and conclude that IIT is
falsified at the first level and unfalsifiable at the second. Recent proposals to define functional
structure without observer-relative maps face the same choice \citep{Kanai2026,Ma2026}. The gap between doing and being is not confined to the published examples,
which are deterministic (among them the system that the computer of \citet{Findlay2024} simulates): it
appears in noisy systems, the only ones that can be integrated in the 2026 version, and in the swap also when every unit
is noisy.

\paragraph{What changes for the unfolding argument.} The unfolding argument needs less than our twins
provide: the input--output function of the introduction, with no correspondence between internal states \citep{Doerig2019}. Our results give its
defender two things. First, where they exist, an equivalence stronger
than its premise, though for feedforward systems with loops: exact twins of fixed size,
from every state and for unlimited time, which is what \citet{Usher2021}, who also dismisses unrolled
networks as too large, found missing in classical unfoldings. The networks of the unfolding argument have neither directed cycles nor
loops \citep[Fig.~4]{Doerig2019}, so they cannot follow in lockstep a system that never fully forgets its
past (Section~\ref{sec:choices}). Second, in the 2026 version the published examples of the dissociation no
longer dissociate, so the debate needs noisy examples such as ours. The argument itself is untouched by
the revision: a noisy recurrent network can be integrated, and a network without
directed cycles or loops has no complex at all, since a unit that does not depend on its own state specifies
nothing about itself. A caveat for both sides follows: with loops, a feedforward system need not
be a zombie, because it can keep a monad with the same $\phis$ (Section~\ref{sec:same}). Our impossibility results are no obstacle to the unfolding argument; they show that the
answer depends on the standard of equivalence (Table~\ref{tab:criteria}), and that with varying inputs,
the setting of the argument, step-by-step twins are harder to come by, not easier
(Theorem~\ref{thm:machines}). \citet{Herzog2022} answer Usher that size is a practical question, not a
principled one. What we can prove points the same way: the networks of Theorem~\ref{thm:affine} have
twins of at most twice their size at every noise level, and our lower bound is large only where
integration is small (Section~\ref{sec:price}).

\paragraph{Can the difference be tested?} \citet{Doerig2019} observe
that experiments that intervene on the brain, with electrodes or magnetic stimulation, are still
input--output experiments: the intervention is one more input. Theorem~\ref{thm:machines} makes this
precise for lockstep twins, and the flips of Section~\ref{sec:inputs} illustrate it for interventions
that permute the states: what separates the
swap from its twin is that the same intervention touches one unit in one system and two in the other,
and seeing this takes access to the units that does not go through the behaviour of the system. An
implementationist reading of IIT predicts differences of this kind and no others. Whether they count as
empirical tests is what the unfolding debate is about \citep{Kleiner2021a,Herzog2022}.

\paragraph{Deterministic and fully random units.} The memory units of pre-sampled twins fail the first
of the two conditions of \citet[p.~24]{Tononi2025} (Section~\ref{sec:renaming}) and the noise units the
second. An IIT theorist may conclude that these twins are not systems of units at all. This does not
give them a complex. At the grain of their components they have none, and grouping components does not
help: a coarser unit must be ``maximally irreducible within''
\citetext{\citealp[pp.~19--20]{Albantakis2023}; \citealp{Marshall2026}}, and no set of two or more units
of a feedforward system is integrated (Lemma~\ref{lem:corSC}). Nor are idealised units needed for a
twin. At
every pair of noise levels the doubly noisy swap has an exact twin of six units, five of them noisy and
one deterministic, though its noisy coins copy themselves and are monads (Supplementary
Text~\ref{app:new}).
And a little noise on every unit of a pre-sampled twin gives an approximate twin
whose only complexes, in the case we computed, are single units with $\phis\le0.016$ ibits, against $0.304$
for the original (Supplementary Text~\ref{app:new}), much as IIT says of a computer that simulates another
system \citep{Findlay2024}. Whether exact twins exist in which every unit meets both conditions remains open
(Supplementary Text~\ref{app:new}). Our claims concern the twin as a system of units, not the machine
that realises it.

\paragraph{Beyond IIT.} Only the statements about $\phis$ and complexes depend on IIT. The results on the
existence and size of twins concern recurrence itself. They apply to any theory that ties consciousness
to recurrent causal structure, such as recurrent processing theory \citep{Lamme2006}, once it is stated
for binary units in discrete time and counts as non-recurrent a unit that depends only on its own past
and on units of lower rank: in the cases covered by Theorems~\ref{thm:affine} and~\ref{thm:det}, a recurrent system has a feedforward twin. For machine consciousness, the 2026 version has a consequence that does not depend on
twins: by Lemma~\ref{lem:phibound}, applied to each set of gates with its own deviation
probability, if every gate of a computer errs with probability at most $p$ at each step, a set
of $k\ge2$ gates deviates with probability $\varepsilon_A\le kp$, and, with the other gates held in their
current state, it has $\phis\le k\varepsilon_A\le k^2p$ ibits at every state when $kp\le\frac12$, at the
grain of its gates and whatever its architecture. For present hardware $p$ is tiny: an uncorrected memory
cell has a soft-error rate of about $1.6$ failures per $10^{12}$ bit-hours \citep[p.~264]{Baumann2005},
and latches and logic gates are less sensitive \citep[p.~262]{Baumann2005}. At one step per nanosecond
this gives $p\approx4\times10^{-25}$, so even a set of $10^{10}$ gates has $\phis<10^{-4}$ ibits. Sets of
gates with $k^2p\ll1$ are barely integrated; for larger sets the bound says nothing.

\paragraph{Scale and open problems.} How the price grows with the size of the original system is partly
open. For the systems of Theorem~\ref{thm:affine} it is linear and independent of the noise. In general, with noise on many units the $\varepsilon$ of
Theorem~\ref{thm:tradeoff}, the probability that the system as a whole leaves its skeleton, is close
to~1, and the bound bites only through a lumpable quotient that
follows a skeleton with such a cycle and is less noisy than the whole, such as a part that receives no
arrows from the rest; for the ring of three the quotients give no better bound (Supplementary Text~\ref{app:new}). Whether systems with a cycle
of length not a power of~2 have twins is open outside the cases of Section~\ref{sec:price}, also at
noise levels at which they are well integrated (the ring of three at $\varepsilon=0.1$).

\paragraph{Limitations.} Apart from Section~\ref{sec:inputs}, our systems have no external inputs, or
constant ones; for noisy machines the existence of twins is open in general (Supplementary Text~\ref{app:new} gives one example). All existence results are for
reversible skeletons. The general one (Theorem~\ref{thm:affine}) covers networks of exclusive-or gates,
which are not models of neurons, and some networks of threshold units; for threshold networks in general
we have no criterion, and no obstruction beyond Theorems~\ref{thm:noiso} and~\ref{thm:tradeoff}. Every lower bound assumes binary units and lockstep
(Section~\ref{sec:choices}). The values computed with PyPhi are for systems of two to four units, and
the three-unit census uses noise on one unit, at levels $0.1$, $0.2$
and~$0.3$ (Supplementary Text~\ref{app:census}).
Macro units and coarse-graining in time \citep{Hoel2016,Marshall2026} are not treated; whether a twin
read at a coarser temporal grain can be integrated is open. The size of a twin does not count the
units needed to compute its readout~$h$.

\section{Conclusions}\label{sec:conclusions}

In the 2026 version of IIT, integrated noisy systems can have exact feedforward twins, step by step and
for unlimited time: when the skeleton and the flips of the noisy units generate a group whose order is
a power of~2, there is one at every noise level, with one extra unit per noisy unit, and the noisy
3-cycle has one for $\varepsilon\ge\frac17$. For other systems, among them a ring of three noisy units, we do not know
whether twins exist. Renaming the states is not enough when every unit is noisy. When the skeleton has a
cycle whose length is not a power of~2, every binary twin has at least $\log_2(1/\varepsilon)+1$ units. This bound
is large only where the 2026 version finds little integration. A system and an isomorphic twin differ only in how their states are divided among units; a
larger twin also keeps several states for each state of the original, a difference that no observation
of the original's states reveals. Whether such differences are part of the computation is where
computationalism and IIT part ways.

\section*{Use of AI tools}

The authors used Claude (Anthropic), through Claude Code, to assist with writing and running the Python
scripts, with writing and checking the formal proofs, with literature search, and with drafting, editing and
reviewing the text. All statements, proofs,
computations and references were checked by the authors, who take full responsibility for the content.

\section*{Funding}

JRP and FST were partially supported by the Ministry of Science, Innovation and Universities, AEI and FEDER
projects PID2024-156228NB-I00 (JRP and FST) and PID2024-157876NA-I00 (FST). JRP also thanks IMUS-María de Maeztu
grant CEX2024-001517-M -- Apoyo a Unidades de Excelencia María de Maeztu for supporting this research, funded by
MICIU/AEI/10.13039/501100011033.

\section*{Data availability}

No empirical data were generated or analysed. The Lean~4 library (Supplementary Text~\ref{app:formal}), the Python scripts, the exact rational certificates for
Supplementary Proposition~\ref{prop:certified} and the output of the three-unit census are available
on Zenodo \citep{SolerToscano2026}, at \url{https://doi.org/10.5281/zenodo.25288428}. Integrated information was computed with PyPhi \citep{Mayner2018},
development version 2.0.0.dev0 (commit \texttt{134a8f3}), preset \texttt{iit4\_2026}.

\section*{Conflict of interest}

None declared.

\section*{Author contributions}

\noindent José R. Portillo: Conceptualization, Formal analysis, Investigation, Validation, Writing -- original draft, Writing -- review \&
editing.

\noindent Fernando Soler-Toscano: Conceptualization, Formal analysis, Investigation, Methodology, Software,
Validation, Visualization, Writing -- original draft, Writing -- review \& editing.

\bibliographystyle{plainnat}
\bibliography{references}

\clearpage
\appendix
\renewcommand{\thesection}{S\arabic{section}}
\setcounter{section}{0}
\setcounter{theorem}{0}
\renewcommand{\thetheorem}{S\arabic{theorem}}
\setcounter{figure}{0}
\renewcommand{\thefigure}{S\arabic{figure}}
\setcounter{table}{0}
\renewcommand{\thetable}{S\arabic{table}}

\begin{center}
{\Large\bfseries Supplementary material}\\[4pt]
When does an integrated system have a feedforward twin?
\end{center}

\noindent Results, figures and tables in this supplement are numbered S1, S2, \dots; references without
the prefix are to the main text.

\section{Proof of the deterministic criterion}\label{app:sylow}

A \emph{group} of permutations is a set of permutations that contains every composition and every
inverse of its members, and a \emph{subgroup} is a group contained in another one. The proof of part~1
of Theorem~\ref{thm:det} uses two classical facts about groups of permutations: a permutation whose
order is a power of~2 lies in a \emph{Sylow 2-subgroup}, a largest subgroup whose size is a power of~2,
and all these subgroups are obtained from any one of them by renaming the elements. We show that the
feedforward dynamics form such a subgroup \citep{Kaloujnine1948,Maubach2011}.
Without the triangular condition Lemma~\ref{lem:period} fails: the ring of three copying units has
two 3-cycles \citep[Fig.~2]{GolesSalinas2008}. The second example of \citet{Mayeux2026b}, with a 2-cycle
and a 6-cycle on three units, has order~6, so by Theorem~\ref{thm:det}, part~2, it has no binary feedforward twin either.

For a fixed ranking of the units, a feedforward bijection of the states $\{0,1\}^n$ updates each unit as
$x_i\oplus g_i(x_1,\dots,x_{i-1})$ for some Boolean function $g_i$ of the lower units. Indeed, the units
of rank below $i$ evolve on their own, so the map induced on them is onto, hence a bijection; given the
lower units, unit $i$ must therefore be updated by a bijection of $\{0,1\}$, either the identity or the
flip. These maps form a group $\mathcal T_n$ with $\prod_{i=1}^n2^{2^{i-1}}=2^{2^n-1}$ elements, one
factor for each choice of a function $g_i$. The largest power of~2 dividing $(2^n)!$, the number of all
permutations of the states, is also $2^{2^n-1}$, so $\mathcal T_n$ is a Sylow 2-subgroup. If $f$ has
order $2^k$, it therefore lies, after a recoding $\sigma$ of the states, in $\mathcal T_n$:
$\sigma f\sigma^{-1}$ is feedforward. Conversely, every element of $\mathcal T_n$ has order a power of~2,
and a recoding does not change the order.

For the counter, a binary counter of $K$ bits adds one at each step and starts again from $0$ after
$2^K$ steps; it is triangular, because adding one never carries information from higher digits to lower
ones. The storage bits keep a state $x$ and never change, and the lumping $h(c,x)=f^c(x)$ maps the move
from $(c,x)$ to $(c+1,x)$ onto the move from $f^c(x)$ to $f^{c+1}(x)$, also when $c$ wraps around,
because $f^{2^K}$ is the identity. Part~2 is proved in the main text. \qed

With silent steps the restriction on the order disappears (Table~\ref{tab:criteria}): for $f$ of any
order $N$, take a counter of $K$ bits with $2^K\ge N$ and read $f^c(x)$ when $c<N$ and a pause when
$c\ge N$; when the counter wraps around, $f^0(x)=x=f^N(x)$.

\section{Pre-sampling: the exact condition}\label{app:presampling}

A \emph{Markov chain} is a system of states with transition probabilities $N(x,x')$ from each state $x$
to each state $x'$, not necessarily built from units. A Markov chain on strings of $m$ bits has
\emph{lumpable prefixes} if, for every $k\le m$, the first $k$ bits on their own form a Markov chain,
that is, the probability of the next first $k$ bits depends only on the current first $k$ bits. This is
what being feedforward means for a chain: the first bits ignore the later ones.

\begin{proposition}\label{prop:flagiff}
A Markov chain $M$ in which every state can be entered has a binary feedforward twin if and only if,
for some $m$, a Markov chain on strings of $m$ bits with lumpable prefixes lumps onto $M$.
\end{proposition}

A twin, with its units listed by rank, is such a chain. The converse needs a construction, because such a
chain need not be a system of units in the sense of IIT: units must draw their next values independently
of each other, whereas the bits of the chain may be drawn jointly. But the chain is a \emph{mixture of
triangular maps}: each step can be generated by first choosing at random one triangular map $G_J$ from a
list, with fixed probabilities, and then applying it. To see this, draw the new first bit given the
current first bit, then the new second bit given the current first two bits and the new first bit, and
so on; because the prefixes are lumpable, none of these draws depends on later bits. Fixing in advance
the outcome of every such draw, in every possible situation, gives a triangular map, and choosing these
outcomes at random, independently, with the right probabilities, reproduces the chain. A feedforward
system of units implements this by \emph{pre-sampling}, that is, by drawing the random choice one step
ahead (Proposition~\ref{prop:flag}). Noise units of lowest rank, which depend on nothing, draw at each
step the index $J$ of a map. Memory units, one for each bit of the chain, apply the map drawn at the
previous step, $z'=G_{J(b)}(z)$, where $b$ is the current state of the noise units and $z$ that of the
memory units. Each memory unit is thus updated without any randomness of its own, and no joint draw is
needed. The lumping reads $\hat h(b,z)=G_{J(b)}(z)$: the memory after the move that is already drawn.
Writing a stochastic matrix as a mixture of deterministic ones, and realising it by one random
source that drives deterministic logic, goes back to \citet[Ch.~I, Sect.~3 and Lemma~3.1]{Paz1971}; for
Markov chains it is the random mapping representation \citep[Prop.~1.5]{LevinPeres2017}, and the
cascade with a random source is \citet[Claim~2]{Maler1995}. What the construction above adds is that
the maps are triangular for one ranking of binary units. \citet[Sect.~2.1]{Hanson2019} note that
non-deterministic systems can also be described as automata, citing Maler, and leave this
generalisation aside.
Because the fresh draw of the noise units is independent of everything else, $\hat h$ is a lumping onto
the chain; composed with the lumping onto $M$, it gives the twin, which covers every state because that
lumping does and every state of $M$ can be entered.

We call the least $m$ such that a chain on strings of $m$ bits with lumpable prefixes lumps onto $M$ the
number of \emph{memory bits} that $M$ needs, the memory units of a pre-sampled twin; pre-sampling adds
noise units to them. A mixture of $K$ maps
needs at most $K-1$ noise units: with suitably biased coins, the index can be taken as the first noise
unit that comes up~1. Theorem~\ref{thm:tradeoff} also holds for the number of memory bits, with the same
proof applied to the chain.

\section{The noisy 3-cycle}\label{app:cycle3}

\begin{figure}[t]
\centering
\begin{tikzpicture}[st/.style={circle,draw,minimum size=8mm,inner sep=0pt,font=\small},
    unit/.style={circle,draw,thick,minimum size=8mm,inner sep=0pt},
    noise/.style={circle,draw,thick,dashed,minimum size=8mm,inner sep=0pt},
    pr/.style={font=\footnotesize,inner sep=1pt},
    >={Stealth[length=2mm]}, every loop/.style={min distance=6mm,looseness=7}]
  \node[st] (q00) at (0,0)      {00};
  \node[st] (q01) at (2.1,0)    {01};
  \node[st] (q10) at (1.05,1.7) {10};
  \node[st] (q11) at (3.5,1.2)  {11};
  \draw[->] (q00) -- node[pr,below] {$1-\varepsilon$} (q01);
  \draw[->] (q01) -- node[pr,right] {$1-\varepsilon$} (q10);
  \draw[->] (q10) -- node[pr,left] {$1-\varepsilon$} (q00);
  \draw[->,dashed] (q10) to[bend right=40] node[pr,left] {$\varepsilon$} (q01);
  \draw[->,dashed] (q00) edge[loop left] node[pr,left] {$\varepsilon$} ();
  \draw[->,dashed] (q01) to[bend right=15] node[pr,right] {$\varepsilon$} (q11);
  \draw[->,dashed] (q11) to[bend right=20] node[pr,above] {$\varepsilon$} (q10);
  \draw[->] (q11) edge[loop above] node[pr,above] {$1-\varepsilon$} ();
  \node[font=\small] at (1.7,-1.0) {(a) noisy 3-cycle};
  \begin{scope}[xshift=5.3cm]
    \node[st] (r0) at (0,0)      {0};
    \node[st] (r1) at (2.0,0)    {1};
    \node[st] (r2) at (1.0,1.7)  {2};
    \draw[->] (r0) -- node[pr,below] {$1-\varepsilon$} (r1);
    \draw[->] (r1) -- node[pr,right] {$1-\varepsilon$} (r2);
    \draw[->] (r2) -- node[pr,left] {$1-\varepsilon$} (r0);
    \foreach \q/\d in {r0/left,r1/right,r2/above}
      \draw[->,dashed] (\q) edge[loop \d] node[pr,\d] {$\varepsilon$} ();
    \node[font=\small] at (1.0,-1.0) {(b) rotation of $\mathbb Z_3$};
  \end{scope}
\end{tikzpicture}
\caption{The two noisy dynamics of Supplementary Texts~\ref{app:cycle3} and~\ref{app:propagation}.
(a)~The noisy 3-cycle: the skeleton $f_3$ (solid arrows, probability $1-\varepsilon$) with noise of
level $\varepsilon$ on the second unit (dashed arrows, probability $\varepsilon$). The noise flips the
second bit of the successor: from $00$ it makes the system stay, from $10$ it sends it back to $01$,
and from $01$ and $11$ it moves it into or out of the fixed point $11$. (b)~The rotation of
$\mathbb Z_3$, which moves from $a$ to $a+1$ modulo~3 or, with probability $\varepsilon$, stays.}\label{fig:noisy}
\end{figure}
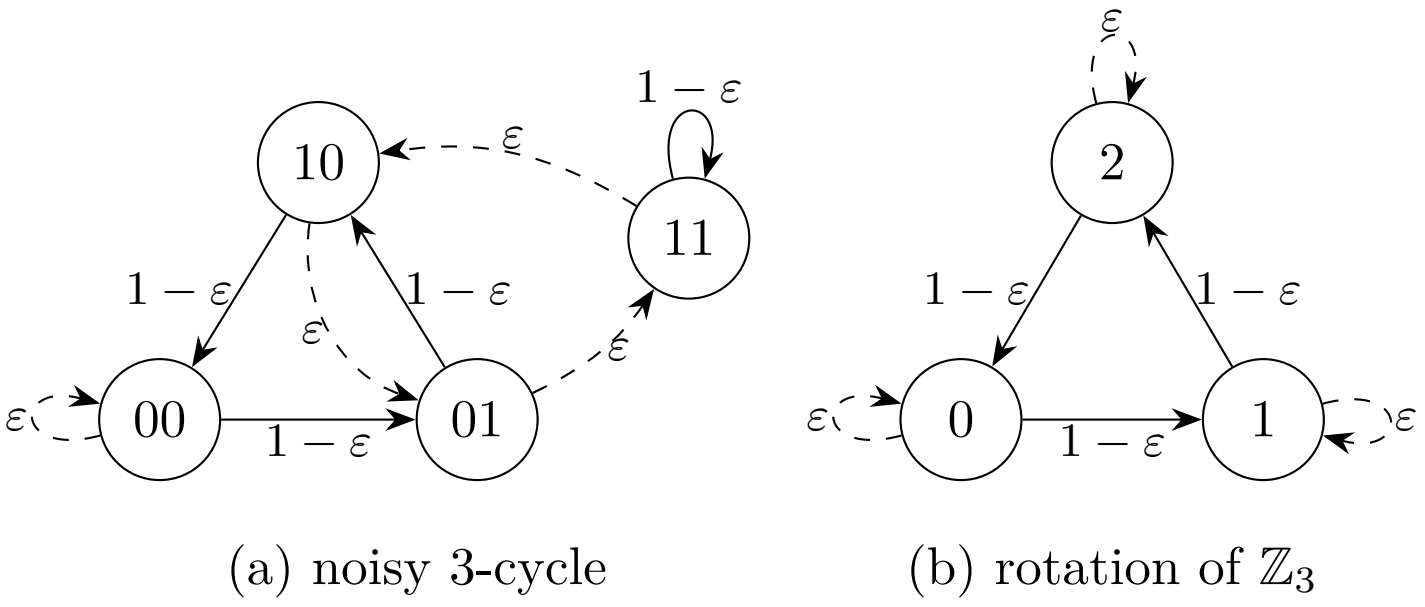

The \emph{noisy 3-cycle} is the dynamics $f_3$ of Section~\ref{sec:price} ($u_1'=u_2$, and $u_2'$ equal
to 1 exactly when $u_1=u_2$) with noise of level $\varepsilon$ on the second unit
(Figure~\ref{fig:noisy}a). Without noise it has no twin (Theorem~\ref{thm:det} and the remark after
Lemma~\ref{lem:period}).

\begin{proposition}\label{prop:f3phi}
For $0<\varepsilon<\frac12$ and every state~$s$, the noisy 3-cycle has
$\phis(s)=\min\{(1-\varepsilon)\log_2(2(1-\varepsilon)),\,-\log_2(1-\varepsilon)\}>0$, the value for the
noisy swap.
\end{proposition}

\begin{proof}
The calculation of Box~\ref{box:iit} carries over. The skeleton $f_3$ permutes the states, so every
state has the unconstrained probability $q=\frac14$, and the cause probabilities are
$c(\tilde s\mid s)=T(s\mid\tilde s)$. The specified effect is $f_3(s)$, reached with probability
$1-\varepsilon$, and the specified cause is the state that $f_3$ sends to $s$. Cutting $U_1\to U_2$
turns $u_2'$ into a fair coin, since $u_2'$ depends on whether $u_1=u_2$; cutting $U_2\to U_1$ turns
$u_1'$ into a fair coin and leaves $u_2'$ as it was; cutting both does both. The specified effect thus
has partitioned probabilities $\frac12$, $\frac12(1-\varepsilon)$ and $\frac14$, exactly as for the
swap, and the cause side gives the same values.
\end{proof}

PyPhi gives the same values from $\varepsilon=0.01$ to $0.49$. For $\varepsilon$ up to about $0.195$ the
second unit on its own has the same $\phis$ as the pair (above that, its cause side, averaged over the
first unit as in Box~\ref{box:iit}, step~6, is smaller). IIT~4.0 breaks such ties by $\Phi$
\citep[S1 Text]{Albantakis2023}, and the pair wins at every state ($\Phi=1.53$ against $0.59$ ibits at
state $00$, for $\varepsilon=0.1$); under the rule that tied overlapping sets exclude each other
\citep[p.~6]{Marshall2023}, neither would be a complex. Ties are a known source of non-uniqueness in IIT
\citep[for IIT~3.0]{Hanson2023}. Below $\varepsilon\approx0.195$, then, the noisy 3-cycle is a complex
of two units only by IIT's rule for ties. Above it, and below~$\frac12$, it is a complex without ties,
and Proposition~\ref{prop:certified} gives it twins without any complex for every $\varepsilon\ge\frac17$: for
$\varepsilon\in(0.195,\frac12)$ the conclusion does not depend on the rule for ties. Like the minimal pair,
the noisy 3-cycle has a deterministic unit, which \citet[p.~24]{Tononi2025} would not admit
(Section~\ref{sec:renaming}).

\begin{corollary}\label{cor:phi}
Let $0<\varepsilon\le\frac14$. Every binary feedforward twin of the noisy 3-cycle has at least
$\log_2(1/\phis)+\log_2(1/\ln2)+1\approx\log_2(1/\phis)+1.53$ units, where $\phis$ is the value, in ibits
and the same at every state, of the system integrated information of the noisy 3-cycle.
\end{corollary}

\begin{proof}
For $\varepsilon\le\frac14$ the differentiation is the smallest term (Figure~\ref{fig:phieps}), so
$\phis=-\log_2(1-\varepsilon)$ by Proposition~\ref{prop:f3phi}, that is,
$\varepsilon=1-2^{-\phis}\le\phis\ln2$. Theorem~\ref{thm:tradeoff} gives
$m\ge\log_2(1/\varepsilon)+1\ge\log_2(1/(\phis\ln2))+1$.
\end{proof}

\begin{proposition}\label{prop:certified}
The noisy 3-cycle has binary feedforward twins with four memory bits for every
$\varepsilon\in[\frac14,\frac12]$, and with five for every $\varepsilon\in[\frac17,\frac12]$. The
rotation of $\mathbb Z_3$ that stays with probability $\varepsilon$ has twins with four memory bits for
every $\varepsilon\in[\frac18,\frac12]$.
\end{proposition}

\begin{proof}
For a fixed assignment $h$ of the bit strings to the states of the noisy system, the conditions of
Proposition~\ref{prop:flagiff} are linear in the transition probabilities and in $\varepsilon$ together,
so the noise levels for which a twin exists form an interval; we give exact rational certificates for
its ends. The right end, $\varepsilon=\frac12$, is used only in this convexity argument: there the noisy unit
is a fair coin and the noisy 3-cycle is not integrated (noise is defined by $0<\varepsilon<\frac12$), so
the integrated systems that these certificates give twins to are those with $\varepsilon\in[\frac14,\frac12)$
and $\varepsilon\in[\frac17,\frac12)$.
\end{proof}

For four bits the certificates give the transition probabilities, rational numbers with denominators at
most~8, checked in exact arithmetic. For five bits they give, for one fixed $h$, mixtures of 22 and 24
triangular maps with rational weights. Each map is checked to be triangular and, at every state, to
follow either $f_3$ or its \emph{noisy branch}, $f_3$ with the second bit of the image flipped; the
noisy branch is checked to occur with probability exactly $\varepsilon$ at every state. These mixtures
were found by a linear program that, for fixed $h$, minimises $\varepsilon$ over all mixtures, adding
maps one at a time. With pre-sampling, the five-bit twins at $\varepsilon=\frac17$ and
$\varepsilon=\frac12$ have $5+21=26$ and $5+23=28$ binary units in all; in between, the mixture of the
two has at most 46 maps, hence at most 50 units.

The thresholds found so far (Figure~\ref{fig:tradeoff}) lag about one memory bit behind those of the
rotation of $\mathbb Z_3$ (Supplementary Text~\ref{app:propagation}). The deviations of the noisy 3-cycle
from $f_3$ are not stays (from $10$, for instance, the noise leads back to $01$), so the construction for
the rotation does not apply directly. Local searches and simulated annealing with six memory bits, seeded
with the certified five-bit assignment, have not improved on $\varepsilon=\frac17$. Whether the number
of memory bits that the noisy 3-cycle needs exceeds $\log_2(1/\varepsilon)$ by at most a constant, and
whether it has twins at every noise level, is open. For $m=2$
memory bits no noise level below $\frac12$ works, by Theorem~\ref{thm:tradeoff}; for $m=3$ a mixed-integer
program reports the same, without an independent proof (the theorem gives only $\varepsilon\ge\frac14$).

\section{The rotation of $\mathbb Z_3$}\label{app:propagation}

The \emph{rotation of $\mathbb Z_3$}, where $\mathbb Z_3$ stands for the numbers $0,1,2$ counted
modulo~3, moves from state $a$ to $a+1$ modulo~3 with probability $1-\varepsilon$ and stays where it is
with probability $\varepsilon$, its \emph{stay probability} (Figure~\ref{fig:noisy}b). It is not a
system of binary units, but it is the simplest dynamics with a cycle of length~3, the source of the
obstruction.

\begin{theorem}\label{thm:z3}
For odd $m\ge3$ and every $\varepsilon\in[2^{-(m-1)},1]$, a chain on strings of $m$ bits with lumpable
prefixes lumps onto the rotation of $\mathbb Z_3$ with stay probability $\varepsilon$, and the rotation
has a binary feedforward twin with $2m$ units. Consequently, the number $m(\varepsilon)$ of memory bits
it needs satisfies $\log_2(1/\varepsilon)+1\le m(\varepsilon)$${}\le\log_2(1/\varepsilon)+3$, and its
smallest twin has between $\log_2(1/\varepsilon)+1$ and $2\log_2(1/\varepsilon)+6$ units.
\end{theorem}

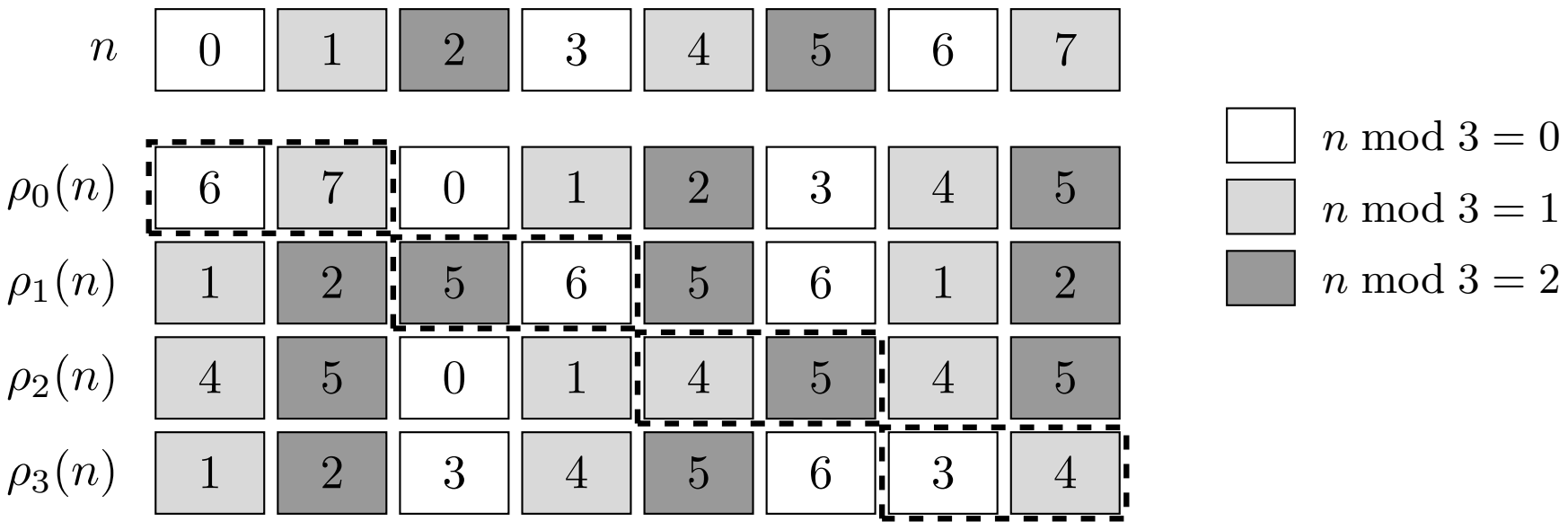
\begin{figure}[t]
\centering
\begin{tikzpicture}[x=9mm,y=7mm,
    lab0/.style={fill=white}, lab1/.style={fill=black!15}, lab2/.style={fill=black!40},
    cell/.style={draw,minimum width=8mm,minimum height=6mm,inner sep=0pt,font=\small}]
  \def\shade#1{\ifcase#1 lab0\or lab1\or lab2\fi}
  \node[font=\small,anchor=east] at (-0.6,0) {$n$};
  \foreach \n in {0,...,7} {
    \pgfmathtruncatemacro{\l}{mod(\n,3)}
    \node[cell,\shade{\l}] at (\n,0) {$\n$};
  }
  \foreach \k/\imgs in {0/{6,7,0,1,2,3,4,5},1/{1,2,5,6,5,6,1,2},2/{4,5,0,1,4,5,4,5},3/{1,2,3,4,5,6,3,4}} {
    \node[font=\small,anchor=east] at (-0.6,-\k-1.45) {$\rho_{\k}(n)$};
    \foreach \v [count=\n from 0] in \imgs {
      \pgfmathtruncatemacro{\l}{mod(\v,3)}
      \node[cell,\shade{\l}] at (\n,-\k-1.45) {$\v$};
    }
    \pgfmathtruncatemacro{\a}{2*\k}
    \draw[very thick,dashed] (\a-0.5,-\k-1.45-0.48) rectangle (\a+1.5,-\k-1.45+0.48);
  }
  \foreach \l/\t in {0/0,1/1,2/2} {
    \node[cell,\shade{\l},minimum width=5mm,minimum height=4mm] at (8.6,-0.9-0.75*\l) {};
    \node[font=\footnotesize,anchor=west] at (8.95,-0.9-0.75*\l) {$n\bmod3=\t$};
  }
\end{tikzpicture}
\caption{The construction of Theorem~\ref{thm:z3} for $m=3$: the eight states are the numbers
$0,\dots,7$, written with three bits. The top row lists the states $n$; below each state, row $\rho_k$
gives its image $\rho_k(n)$. Shading shows the remainder modulo~3, that is, the state of the rotation that
a number stands for. Each $\rho_k$ is triangular (the last $j$ binary digits of $\rho_k(n)$ depend only on the
last $j$ digits of $n$); $\rho_0$ is one-to-one, the other three are not. The maps are those produced by
the proof of Lemma~\ref{lem:propagation}. Outside the dashed box every cell has the shade that follows
the shade of its column (white, light, dark, white): there $\rho_k$ advances. Inside the dashed box, at
$2k$ and $2k+1$, the cell has the shade of its column: there $\rho_k$ stays. Every state lies in exactly
one box, so choosing one of the four maps at random, each with probability $\frac14$, stays with
probability $\frac14$ at every state; mixing with the identity gives every larger stay
probability.}\label{fig:z3maps}
\end{figure}

The lower bounds are Theorem~\ref{thm:tradeoff}. The construction behind the upper bounds is
arithmetic. Read each string of $m$ bits as a number $n$ between $0$ and $2^m-1$ written in binary, with
the bit of lowest rank as the last binary digit. A map $f$ is then triangular exactly when the last $j$
binary digits of $f(n)$ depend only on the last $j$ digits of $n$, for every $j$. The lumping is the
remainder of the division by~3, $h(n)=n\bmod3$: the number $n$ stands for the state $n\bmod3$ of the
rotation. For each $k<2^{m-1}$ we use a triangular map $\rho_k$ that \emph{stays} at $2k$ and $2k+1$, in
the sense that $h(\rho_k(n))=h(n)$ there, and \emph{advances}, $h(\rho_k(n))=h(n)+1$ modulo~3, at every
other state (Lemma~\ref{lem:propagation}). Choosing one of the $2^{m-1}$ maps $\rho_k$ at random, each
with the same probability, stays with probability $2^{-(m-1)}$ at every state, because every state
belongs to exactly one pair $\{2k,2k+1\}$, and advances otherwise, as the rotation does. Mixing this with
the identity map, which stays everywhere, gives every larger stay probability (Figure~\ref{fig:z3maps}).
The random choice needs only $m$ noise units: $m-1$ fair coins give the index $k$ in binary, and one
biased coin decides between $\rho_k$ and the identity; with the $m$ memory units, the twin has $2m$
units. For example, with $m=3$ the map $\rho_0(n)=n-2$ modulo~8 is triangular (subtraction never carries
information from higher digits to lower ones). It sends $0\mapsto6$ and $1\mapsto7$, which have the same
remainders modulo~3, and it advances at every other state, as in $2\mapsto0$ and $5\mapsto3$.

\begin{lemma}\label{lem:propagation}
Let $m$ be odd. For every $k<2^{m-1}$ there is a triangular map on the numbers $0,\dots,2^m-1$ that
stays at $2k$ and $2k+1$ and advances at every other state.
\end{lemma}

\paragraph{Proof of Lemma~\ref{lem:propagation}.} The map is built two binary digits at a time: the
lower digits follow a map already built for $m-2$ bits, and the two new top digits are chosen so as to
correct the remainder modulo~3.
We prove a stronger statement, by induction on odd $m$: for every $k<2^{m-1}$ there are triangular maps
that advance outside $\{2k,2k+1\}$ and, on $\{2k,2k+1\}$, either stay (mode S) or do not stay (mode N:
they advance or go back). For $m=1$ take the identity and $n\mapsto n+1\bmod2$. Let $m\ge3$ and write
$n=r+2^{m-2}x+2^{m-1}y$, where $r<2^{m-2}$ collects the lower digits and $x,y\in\{0,1\}$ are the two top
binary digits. As $m-2$ is odd, $2^{m-2}\equiv2$ and $2^{m-1}\equiv1\pmod3$, so
$h(n)\equiv h(r)+2x+y\pmod 3$; here $\equiv$ means equality of remainders modulo~3. Let $x_0,y_0$ be the
two top digits of $2k$ and $k'=k\bmod2^{m-3}$; then $n\in\{2k,2k+1\}$ if and only if
$r\in\{2k',2k'+1\}$, $x=x_0$ and $y=y_0$. By induction take a map $g$ on $m-2$ bits for $k'$, in mode S
if $x_0=0$ and in mode N if $x_0=1$, and put $f(n)=g(r)+2^{m-2}b+2^{m-1}c$, where the digit $b$ depends
on $(r,x)$ and the digit $c$ on $n$; then $f$ is triangular. The remainder of $f(n)$ is right when
$2b+c$ takes a prescribed value $t_y$ modulo 3 (or, at a special state in mode N, avoids one). The only
difficulty is that $b$ may not depend on $y$, so the same $b$ must serve for $y=0$ and for $y=1$. With
$b=0$ the sum $2b+c$ takes the values $0,1$, with $b=1$ the values $2,0$; so a common $b$ for $y=0,1$
exists unless $\{t_0,t_1\}=\{1,2\}$. It remains to check that this case never occurs. Let
$D\equiv h(g(r))-h(r)$, the change of remainder under $g$. For $r\notin\{2k',2k'+1\}$ the map $g$
advances, $D=1$, and $b=x$, $c=y$ works. For $r\in\{2k',2k'+1\}$ and $x\neq x_0$, the targets are
$2x+y+1-D$, and they are $\{1,2\}$ only if $D\equiv2x$: this is excluded because $D=0$ when $x_0=0$
(mode S of $g$) and $D\neq0$ when $x_0=1$ (mode N of $g$). For $x=x_0$, if $f$ is built in mode N the
special state only avoids a value and never obstructs; if $f$ is built in mode S the targets are
$2x_0+y_0-D$ and $2x_0+(1-y_0)+1-D$, which are $\{1,2\}$ only if $y_0=0$ and $D\equiv2x_0+1$, again
excluded. \qed

\paragraph{Optimality of the remainder modulo~3.}
The construction is optimal: with this lumping, no mixture of triangular maps on $m$ bits has a stay
probability below $2^{-(m-1)}$. The reason is that a triangular map that only stays or advances must stay
at some odd number. Its last binary digit depends only on the last digit of $n$, so it sends all odd
numbers $2u+1$ to numbers $2v(u)+p$ with the same last digit $p$. If it advanced at every odd number,
$u\mapsto v(u)$ would be a triangular map on $m-1$ bits with $v(u)\equiv u+1+p\pmod3$, advancing (or
going back) everywhere; its periodic orbits would have lengths divisible by~3, against
Lemma~\ref{lem:period}. Each map of the mixture only stays or advances, because the rotation never goes
back; so the mixture stays with probability $\varepsilon$ at each of the $2^{m-1}$ odd numbers only if
$2^{m-1}\varepsilon\ge1$. No other
assignment $h$ does better: Theorem~\ref{thm:tradeoff}, whose proof extends this argument to every
lumping, gives $2^{m-1}\varepsilon\ge1$ for all of them, so the remainder modulo~3 is optimal among all
assignments.

\paragraph{Other rotations.} The construction uses that $2\equiv-1$ modulo~3. For the rotation of
$\mathbb Z_5$ a mixed-integer program over all assignments $h$ finds the smallest stay probability $1$
with three memory bits, proved optimal, and $\frac12$ with four and with five, the latter at the time
limit and without a dual bound; we know no construction that halves $\varepsilon$ with each further bit.

\section{The census of three units}\label{app:census}

\citet[Sect.~3 and Fig.~5]{Albantakis2019} computed an earlier measure of integration for all
40\,320 reversible dynamics of three binary units, without noise; some of them are feedforward and
have $\Phi=0$. Our census adds noise and asks which dynamics keep a feedforward twin.

We examined all reversible dynamics of three binary units whose order is a power of~2, with noise of
level $0.1$ on one unit: 872 systems up to symmetry. A recoding gives again a system of independent
units, for any $\varepsilon\in(0,\frac12)$, exactly when it maps every edge of the cube in the noisy
direction to an edge of the cube, whose direction may change from state to state (3456 recodings).
Dynamics are grouped by the 16 symmetries that fix the noisy unit, and twins by the 48 symmetries of
their units. Of the 872 systems, 336 have isomorphic feedforward twins; 83 of these are themselves
feedforward, and the other 253 are recurrent, with 1860 twins in all. In 186 of the 253 the largest
$\phis$ lies, at some state, in a set of two or more units; in 24 of these only by IIT's rule for ties.
For each original state $x$ and twin $\sigma$ we compared, with PyPhi, $\phis$ of all sets of units at
$x$ with $\phis$ of the twin's single units at $\sigma(x)$ (larger sets of a twin have $\phis=0$ by
Lemma~\ref{lem:corSC}), and $\Phi$ of the best sets. Of the 14\,880 pairs of a state and a twin, 6668 have the original's largest
$\phis$ in a set of two or more units; in these the twin keeps the same $\phis$ in a single unit in 68\%,
has a monad with larger $\phis$ in 2\%, and has no integrated unit in 30\%. In 1050 other pairs the
original has no integrated set and the twin has a monad: renaming can also create integration. Where both
are integrated, $\Phi$ of the twin's best unit divided by $\Phi$ of the original's best set has median
$0.49$ and ranges from $0.04$ to $3.7$, so the halving of Section~\ref{sec:same} is not general. Systems are
counted up to symmetry and twins up to the 48 symmetries of their units: 156 twins, of 39 systems, have no
complex at any state.

In all of these the unit that receives the noise changes with the state. In the simplest example a
deterministic unit alternates between 0 and 1 and decides which of the other two units is noisy; each of
these has an uncertain effect at one step and an uncertain cause at the next, never both, and $\phis$,
which takes the smaller of the two sides, is~0 at every state. This uses the averaging of
Box~\ref{box:iit}, step~6, and the grain of one update: with the outside units held fixed on both sides,
as in \citet[Eq.~1]{Marshall2023}, these noisy units would be monads. In this example
$f=(2,4,0,6,1,7,5,3)$ and $\sigma=(0,1,2,6,3,7,5,4)$ in the order $000,001,\dots,111$ of
$(u_1,u_2,u_3)$; in the twin the second unit is the clock. The 936 twins that keep the noise on one unit
all keep a monad at some state. With one noisy unit, then, renaming can move the complex, increase its
$\phis$ or remove it.

With noise of level $0.2$ and $0.3$ the same 156 twins have no complex. Among the pairs with the
original's largest $\phis$ in two or more units (6448 and 6364), the twin keeps the same $\phis$ in 62\% and
51\%, has a larger one in 9\% and 13\%, a smaller positive one in none and 7\%, and none in 29\% in both
cases; 180 systems have their largest $\phis$ in two or more units at some state, 8 of them only by ties.
The 156 twins without any complex depend on how the background is treated: with the outside units held in
their current state on both sides, as in \citet[Eq.~1]{Marshall2023} and in the formalisation, every one
of the 1860 twins has a monad at some state, at the three noise levels.

\section{Further proofs}\label{app:new}

\paragraph{Proof of Theorem~\ref{thm:noiso}.} From $x$ the system moves to $f(x)\oplus\xi$, and since
$f$ is a bijection every state $c$ is a value of $f$. The law of $c\oplus\xi$ has full support and
logarithm $\sum_ia_i[w_i\ne c_i]+\mathrm{const}$, with $a_i=\log(\varepsilon_i/(1-\varepsilon_i))\ne0$. If
its image under $\sigma$ is a product law, this logarithm, with $w=\sigma^{-1}(y)$, is a real-affine
function of $y$. Subtracting the expressions for $c$ and $c\oplus e_k$ shows that $(\sigma^{-1}(y))_k$ is
a real-affine function of $y$ with values in $\{0,1\}$; such a function has at most one non-zero
coefficient (two would produce a value $2$ or $-1$), and it is not constant, so it is a literal $y_j$ or
$1-y_j$. As $\sigma$ is a bijection, distinct coordinates use distinct variables: $\sigma$ permutes and
flips units, and the recoded system is the original one with relabelled units. A lumping between two
systems of $2^n$ states that covers every state is a recoding.

\paragraph{Proof of Theorem~\ref{thm:affine}.} Let the skeleton $T$ and the flips of the noisy units
generate a group whose order is a power of~2. As in the proof of Theorem~\ref{thm:machines} below, one
recoding $\sigma$ makes every element of the group triangular for one ranking of the units; in particular
every noisy step $x\mapsto T(x)\oplus\xi$, where $\xi$ flips some of the noisy units, becomes a triangular
map $G_\xi=\sigma\circ(T\oplus\xi)\circ\sigma^{-1}$. In the coordinates $\sigma$ the system is therefore
the mixture of the maps $G_\xi$, chosen with the probabilities of the flips, and
Proposition~\ref{prop:flag} gives the twin: one coin for each noisy unit, with its noise level as bias,
and $n$ memory units, read through $\sigma^{-1}$. For a linear network the maps $x\mapsto A^jx\oplus v$
form a group whose order is the order of $A$ times $2^n$, which contains the skeleton and the flips. A
direct construction gives explicit coordinates in this case. If the skeleton $T$ has order $2^j$, then
$A^{2^j}=I$, so $(A+I)^{2^j}=0$ and $A$ is unipotent; its action $p\mapsto pA$ on row vectors then has an
invariant flag,
given by rows $p_1,\dots,p_n$ with $p_kA\in p_k+\mathrm{span}(p_1,\dots,p_{k-1})$. With $P$ the matrix of
these rows, $R=PAP^{-1}$ is lower triangular with ones on the diagonal, so $PTP^{-1}$ is triangular. The
twin has one coin $B_i$ of bias $\varepsilon_i$ for each noisy unit and $n$ memory units updated by
$z'=Rz\oplus Pc\oplus P\hat b$, where $\hat b$ places the coins in the coordinates of the noisy units; it
is feedforward. The readout $h(b,z)=AP^{-1}z\oplus c\oplus\hat b$ equals $P^{-1}z'$, so the next readout
is $A\,h(b,z)\oplus c\oplus\hat b'$ with $b'$ drawn afresh: exactly the law of the network from $h(b,z)$.
It covers every state, and as in Proposition~\ref{prop:flag} no unit and no larger set is integrated. For
the doubly noisy swap, in the coordinates $y=\sigma(u)$ of Figure~\ref{fig:pair}, the network moves by
$y'=(y_1\oplus y_2\oplus\xi_1,\ y_2\oplus\xi_1\oplus\xi_2)$, triangular for each value of the flips; two
coins of bias $\varepsilon$ and two memory units updated by $z'=(z_1\oplus z_2\oplus b_1,\ z_2\oplus
b_1\oplus b_2)$ form the twin of Figure~\ref{fig:twin4}, read through $\sigma^{-1}$, which gives
$h(b,z)=(z_1\oplus z_2\oplus b_1,\ z_1\oplus b_2)$. The readout applies the step that the coins have
already drawn. Reading the memory alone, through $h'(b,z)=\sigma^{-1}(z)$, also reproduces the noisy
system, one step behind, but only from initial states in which the coins are drawn with their biases and
independently of the memory (weak lumpability, \citealp{Kemeny1960}), not from every state. Exact checks of this twin and of the twin of the
ring of four below, and the values of $\phis$ and $\Phi$ quoted in Sections~\ref{sec:renaming}
and~\ref{sec:price}, are in the
scripts listed in Supplementary Text~\ref{app:formal}.

\paragraph{The ring of four.} In the 2023 formulation, lengthening a cycle of copying units
``would not change the amount of $\phis$'' \citep[p.~33]{Albantakis2023}; in the 2026 formulation $\phis$ grows with the length: at $\varepsilon=0.1$ it is
$-n\log_2(1-\varepsilon)$ for the rings of $n=3$ and $n=4$ units of Section~\ref{sec:price}. With noise $\varepsilon$ on every unit, in the ring of four units of
Section~\ref{sec:price}, unit~$k$ copies unit~$k-1$ (indices modulo~4), so the skeleton is $x\mapsto Ax$
with $A^4=I$. The rows $p_1=(1,1,1,1)$, $p_2=(1,0,1,0)$, $p_3=(1,1,0,0)$ and $p_4=(1,0,0,0)$ form an
invariant flag: $p_1A=p_1$, $p_2A=p_1\oplus p_2$, $p_3A=p_1\oplus p_2\oplus p_3$ and
$p_4A=p_1\oplus p_2\oplus p_3\oplus p_4$. The twin has four coins $B_1,\dots,B_4$ of bias $\varepsilon$,
which receive no arrows, and four memory units $Z_1,\dots,Z_4$, updated by
\begin{align*}
z_1'&=z_1\oplus b_1\oplus b_2\oplus b_3\oplus b_4, & z_2'&=z_1\oplus z_2\oplus b_1\oplus b_3,\\
z_3'&=z_1\oplus z_2\oplus z_3\oplus b_1\oplus b_2, & z_4'&=z_1\oplus z_2\oplus z_3\oplus z_4\oplus b_1,
\end{align*}
feedforward for the ranking $B_1,\dots,B_4,Z_1,\dots,Z_4$. It is read through
$h(b,z)=(z_1\oplus z_2\oplus z_3\oplus z_4\oplus b_1,\ z_4\oplus b_2,\ z_3\oplus z_4\oplus b_3,\
z_2\oplus z_4\oplus b_4)$: the memory holds the previous state $x$ of the ring in the coordinates
$z_k=p_k\cdot x$, $z_1$ being its parity, and the coins hold the flips of the pending step. This is the
construction above with $P$ the matrix of the rows $p_k$, so it is a lumping onto the ring that covers
every state, at every noise level.

\paragraph{The network of threshold units.} Each unit reads all three, $u_1'=[u_1+u_2-u_3\ge1]$, $u_2'=[u_2+u_3-u_1\ge1]$ and $u_3'=[u_1+u_2+u_3\ge2]$, the majority (a bracket
is 1 when the inequality holds and 0 otherwise),
and every unit is noisy. In the order $000,001,\dots,111$ of $(u_3,u_2,u_1)$, read as
binary numbers with $u_1$ as the last digit, the skeleton is the permutation $(0,1,3,5,2,4,6,7)$: it
runs through the cycle $2\to3\to5\to4\to2$ and fixes the other four states. With the three flips it generates a group of
64 permutations, and the recoding $(0,2,1,3,7,5,6,4)$ makes every noisy step triangular. The resulting
twin, with three coins and three memory units, was checked in exact arithmetic to be a lumping onto the
network that covers every state, for noise levels $\frac1{10}$ on every unit, for
$(\frac1{10},\frac17,\frac29)$ and for $\frac13$ on every unit. With noise $0.1$ on every unit (also
$0.05$ and $0.2$) PyPhi finds the whole network to be a complex at the states $010$, $110$, $001$ and
$101$ of $(u_1,u_2,u_3)$, with $\phis(s)=0.456$ ibits and $\Phi(s)$ between $3.48$ and $4.47$, and single
units with $\phis=0.152$ as complexes at the other four. The census of all reversible dynamics of three
units with noise on every unit finds 1408 that meet the criterion of Theorem~\ref{thm:affine}, 896 of
them not linear, 608 of these recurrent and 320 strongly connected; up to the 48 symmetries of the cube,
the last fall into 22 classes, in ten of which every unit is a threshold unit.

\paragraph{Proof of Theorem~\ref{thm:machines}.} Necessity: choosing, for each unit, input and state of
its inputs, one next value of positive probability gives triangular maps $g_i$ with $h\circ g_i=f_i\circ h$,
all for the same ranking; for every input word the composed map is triangular, so by
Lemma~\ref{lem:period} every element of the group has order a power of~2, and by Cauchy's theorem the
group has order a power of~2. Sufficiency: such a group lies in a Sylow 2-subgroup, which is conjugate to
$\mathcal T_n$ (Supplementary Text~\ref{app:sylow}), so one recoding makes every $f_i$ triangular. The
formal proof avoids Sylow's theorem: by induction on the number of units, the states split into two
halves that every element of the group keeps or exchanges, given by a union of orbits if the group does
not act transitively, and otherwise by a central involution, which exists by the class equation. With
noise, draw a random triangular map independently for each position of the shortest bad word; the
composite leaves the composed skeleton with probability at most $l\varepsilon$ at each state, and the
argument of Theorem~\ref{thm:tradeoff}, applied to the composite, which is
triangular, concludes that $2^{m-1}l\varepsilon\ge1$.

\paragraph{Proof of Lemma~\ref{lem:phibound}.} Either the specified effect is the move of $F$, and then its differentiation is at most
$-\log_2(1-\varepsilon_A)$, or it has probability at most $\varepsilon_A$, and then its specification is
at most $k\varepsilon_A$, because the unconstrained probability of a state is at least $2^{-k}$ times its
probability from any given state. The bound follows, because $\phis(A,s)$ never exceeds the intrinsic
information, and on the effect side this is the smaller of the differentiation and the specification of
the specified effect.

\paragraph{Robustness of Theorem~\ref{thm:tradeoff}.} If $h$ is a lumping only up to total variation
$\delta$ at each step, the event $h(g(v))\ne F(h(v))$ has probability at most $\varepsilon+\delta$, because
total variation bounds the difference of the probabilities of any event; the rest of the proof is
unchanged. If $q$ maps the states of $M$ onto those of a chain $M'$ and is itself a lumping (for instance,
the marginal of a set of units that receives no arrows from the others), then $q\circ h$ is a lumping of
the twin onto $M'$ covering every state, and Theorem~\ref{thm:tradeoff} applies to $M'$.
Such quotients also exist in strongly connected systems: in a linear network, if the rows of a matrix
$P$ span a space that $p\mapsto pA$ maps into itself, $x\mapsto Px$ is one. In the ring of three, the
parity $x_1\oplus x_2\oplus x_3$ is a quotient whose skeleton is the identity, and
$(x_1\oplus x_2,\ x_2\oplus x_3)$ is a quotient whose skeleton has a 3-cycle, but it leaves it with
probability $1-(1-\varepsilon)^3-\varepsilon^3$, close to the $\varepsilon$ of the whole ring.

\paragraph{Units with more than two states.} Let the units of a feedforward system, by rank, have
$d_1,\dots,d_m$ states. Every periodic orbit of a triangular map has length $a_1\cdots a_m$ with
$1\le a_i\le d_i$: once the units of lower rank run along a periodic orbit of length $P$, the next unit,
observed every $P$ steps, is updated by a map of its $d_i$ values to itself, which on a periodic orbit
permutes the values visited, so the period becomes $a_iP$. As in part~2 of Theorem~\ref{thm:det}, a
reversible deterministic $f$ then has a twin with units of at most $d$ states only if no cycle length of~$f$
has a prime factor above~$d$. Conversely, if none has, counters of prime sizes at most~$d$, each advancing
when those below it wrap around, count modulo the order $N$ of~$f$, and with $n$ frozen bits $x$ they form
a twin read through $h(c,x)=f^c(x)$; for the 3-cycle $f_3$ one three-state counter and two frozen bits
suffice. With noise, the proof of Theorem~\ref{thm:tradeoff} carries over: maps that fail nowhere on the
$d_1$ slices of the unit of lowest rank can be glued along it, and the union bound runs over the
$d_2\cdots d_m$ states of a slice, so $(d_2\cdots d_m)\,\varepsilon\ge1$ when $F$ has a cycle whose length
has a prime factor above every~$d_i$.

\paragraph{A twin that follows clamping.} Let a machine on two binary units have five inputs: the
swap, and ``set $U_i$ to $v$'' for $i=1,2$ and $v=0,1$, which leaves the other unit as it is. Its twin has
three deterministic units, ranked $Y_0,Y_1,Y_2$, and is read through $h(y)=(y_1,y_2)$ if $y_0=0$ and
$h(y)=(y_2,y_1)$ if $y_0=1$: $Y_0$ records whether the roles of the other two units are exchanged. Under the
swap, $y_0'=1-y_0$ and $Y_1,Y_2$ keep their values; under ``set $U_1$ to $v$'', $y'=(0,v,y_2)$ if $y_0=0$
and $y'=(0,v,y_1)$ if $y_0=1$; under ``set $U_2$ to $v$'', $y'=(1,v,y_1)$ if $y_0=0$ and $y'=(1,v,y_2)$ if
$y_0=1$. $Y_0$ reads only the input and itself, $Y_1$ the input and itself, and $Y_2$ every unit, so the twin
is feedforward. If clamping instead holds $U_i$ at $v$ during a step of the swap, $(u_1,u_2)\mapsto(v,u_1)$
or $(u_2,v)$, only the rule for $Y_2$ changes. With noise on both units of the swap, the same noise on $Y_1$
and $Y_2$ under the swap input keeps $h$ a lumping. These conditions, and the 24 recodings of two units,
were checked exhaustively.

\paragraph{Twins with noisy units.} The four-unit twin of the doubly noisy swap, with noise $\eta$ added
to its memory units and a loop of strength $\kappa$ to its noise units, is a lumping up to $m\eta+k\kappa$
per step ($m$ memory units, $k$ coins), with all units noisy and only tiny one-unit complexes
($\phis\le0.016$ ibits at every state, at $\varepsilon=0.1$, $\eta=\kappa=0.01$). The doubly noisy swap with noise levels $\varepsilon_1,\varepsilon_2$ also has an exact twin of six
units, five of them noisy. By rank, they are coins $C_1,C_2$ with $c_i'=c_i\oplus\zeta_i$, copies $D_1,D_2$
with $d_i'=c_i\oplus\theta_i$, and memory units $Z_2,Z_1$. The memory reads $b=c\oplus d$, two bits drawn
during the previous step and independent of the state before it, and moves by
$z'=(z_1\oplus z_2\oplus b_1,\ z_2\oplus b_1\oplus b_2\oplus\eta)$, with noise $\eta$ on $Z_2$ only; the
readout is $h=\sigma^{-1}(z_1\oplus z_2\oplus b_1,\ z_2\oplus b_1\oplus b_2)$, with $\sigma$ of
Figure~\ref{fig:pair}. The noise of $Z_2$ reaches the readout as a flip of $u_1$, so this is an exact twin
when $\varepsilon_1=\zeta_1*\theta_1*\eta$ and $\varepsilon_2=\zeta_2*\theta_2$, where $p*q=p(1-q)+q(1-p)$.
For $p\in(0,\frac12)$, $p*q$ runs over $(p,\frac12)$ as $q$ runs over $(0,\frac12)$, so every pair of noise
levels is reached, among them $\varepsilon_1=\varepsilon_2=0.1$ (checked in exact arithmetic). Each coin
copies itself with noise, so it is a monad with the $\phis$ of Box~\ref{box:iit} at its level $\zeta_i$:
this twin has complexes. In the construction of Theorem~\ref{thm:affine} we found no way to make every memory unit noisy:
a computation with the Walsh coefficients of the total noise suggests, without a
proof, that a memory unit can carry
independent noise only if its column of $AP^{-1}$ is a standard basis vector, which for all of them at
once would make the network feedforward.

\section{The formalisation}\label{app:formal}

The numbered results are proved in the library \lean{IITTwins}, written in Lean~4 \citep{deMoura2021} with its
mathematical library Mathlib \citep{mathlib2020}. Table~\ref{tab:formal} lists, for each result, the names of
the formal statements. The last file of the library checks every declaration together with everything it depends on:
the proofs use only the three standard axioms of Lean (propositional extensionality, choice and quotients),
and none is left open. The library formalises IIT~4.0 in both its 2023 and its 2026 version;
\lean{sysPhi26\_le} states that at no state does the 2026 value of $\phis$ exceed the 2023 value. It uses
natural logarithms, so formal values are in nats: a formal value $v$ corresponds to $v/\ln2$ ibits (for
instance, \lean{sysPhi26\_noisy\_swap\_tenth} gives $\ln\frac{10}{9}$ nats, that is, $0.152$ ibits). Whether a
value is zero or positive, comparisons and the choice of the minimum partition do not depend on the base.

\citet{Mayeux2026} has formalised independently, also in Lean, the 2023 definitions of IIT~4.0 for binary
units. We import that library without changes, and prove that for every system of two or more binary units,
at every state that can be reached, its $\phis$ is the largest of our values of $\phis$, which is the only one
when the specified states are unique (\lean{sysPhi\_isGreatest}); so at those states both definitions agree on
whether $\phis$ is positive (\lean{hasPhi\_iff\_integ}).

The statements that a system has no complex (\lean{HasComplex}) say that no set of two or more units has
positive $\phis$ at any state in the 2023 version, which implies the same in the 2026 version
(\lean{no\_complex26\_of\_no\_complex}). Lemma~\ref{lem:corSC} is formalised with the units outside the set held
fixed, as in \citet[Eq.~1]{Marshall2023} (\lean{corSC\_on}), and the case with the background averaged on the
cause side is argued after the lemma; for sample twins of the three-unit census, among them the example of
Supplementary Text~\ref{app:census}, we also checked with PyPhi that every set of two or more units has
$\phis=0$. For the rotation of $\mathbb Z_3$, states of $m$ binary units are also read as numbers below $2^m$
(\lean{bits}), and triangular maps are the maps compatible with the congruences modulo the powers of~2
(\lean{Lip}, \lean{onBits\_triangular}).

Some formal statements differ slightly from the text, usually because they are more general.
Proposition~\ref{prop:flag} is formalised for given maps and given laws of the coins (\lean{sampler\_twin}),
and together with Proposition~\ref{prop:flagiff} for chains with lumpable prefixes
(\lean{chain\_imp\_twin}, \lean{twin\_imp\_chain}). Corollary~\ref{cor:phi} is stated for the value $v$ of $\phis$
in nats, as $2^{m-1}v\ge1$; its proof needs only $v\ge\varepsilon$, which holds for
$\varepsilon\le\frac14$ whichever of the terms of $\phis$ is the smaller. In the proof of
Theorem~\ref{thm:tradeoff}, two triangular maps glued along the unit of lowest rank form a triangular map
(\lean{triangular\_glue}), so the union bound runs over the $2^{m-1}$ states with a given value of that unit
(\lean{price\_core}); for a mixture of triangular maps, as when the units are counted as memory units, the
bound is \lean{mixture\_price\_bound}. The lower bound of Theorem~\ref{thm:z3} is an instance of these bounds, for
every reading that covers the three states of the rotation (\lean{z3\_price}, \lean{z3\_optimal}), and the
thresholds for the ring of three are the numerical roots of the inequality of \lean{skeleton\_price}. The
certificates of Proposition~\ref{prop:certified} are matrices of whole numbers with a common denominator; the
kernel of Lean, the part of the program on which all proofs rest, checks them by evaluation. The twin of
Theorem~\ref{thm:z3} with $2m$ units has $m$ coins, one of them biased, that choose the map. Theorem~\ref{thm:noiso}
holds for every twin with the same units, through any lumping that covers every state, because such a
lumping is an isomorphism (\lean{lumping\_same\_card\_miso}); in particular, a twin of the noisy swap with two
units is isomorphic.

Theorem~\ref{thm:det}, part~1, Theorem~\ref{thm:affine} and Theorem~\ref{thm:machines} rest on one
statement, \lean{group\_pow2\_triangular}: a group of bijections of the states whose order is a power of~2 becomes
triangular after one recoding. It is proved by induction on the number of units, with the theory of groups of
prime power order in Mathlib: the states split into two halves that every element of the group either keeps
or exchanges (\lean{exists\_split}). \lean{det\_twin\_iff} joins the two directions of Theorem~\ref{thm:det}, and
\lean{machine\_twin\_isomorphic} those of Theorem~\ref{thm:machines}: a machine with a twin has an isomorphic one.
In Theorem~\ref{thm:affine} the coordinates that make a unipotent $A$ triangular come from a basis built from
the kernels of the powers of $A+I$ (\lean{unipotent\_triangular}). Corollary~\ref{cor:skeleton} holds for every
bijective skeleton, linear or not.

Lemma~\ref{lem:phibound} is stated in nats and for any number $|\alpha|$ of states per unit,
$\phis(A,s)\le\max\{-\ln(1-\varepsilon_A),\varepsilon_Ak\ln|\alpha|\}$ (\lean{phi26\_on\_bound}), for the 2026 version
on subsystems defined as the 2023 one, with the background in its current state; the bound only uses the
effect side, where this is IIT's convention. For single units, which IIT treats by setting $\phis$ to the
intrinsic information, it is stated for the intrinsic information (\lean{ii26On\_bound}). In the same way,
\lean{UnitPhi26} sets $\phis$ of a single unit to its intrinsic information, and \lean{HasComplex26} asks for a set
of two or more units, or a single unit, with positive $\phis$ in the 2026 version. A unit without a loop
specifies nothing about itself (\lean{unit\_no\_self\_loop}), and a deterministic unit has no differentiation
(\lean{unit\_deterministic}). The noise units of a twin built by pre-sampling have no inputs, and its memory
units are deterministic, so the twins of Proposition~\ref{prop:flag} and Theorem~\ref{thm:affine} have no
complex in the 2026 version (\lean{SampleTwin.not\_hasComplex26}).

Three caveats concern the formal definitions. The normalisation $\|\theta\|$ of the minimum partition
(\lean{cutNorm}) is proved equal to that of \citet{Mayeux2026} for any number of binary units, but has been compared
with PyPhi only for two; the positive formal values of $\phis$ are all for two units, and for more units the
formal values are zeros, which do not depend on it. The system integrated information is a relation
(\lean{SysPhi}, \lean{SysPhi26}): if the specified states are not unique, several values are possible, and IIT's
rule for that case is not formalised; the positive values quoted have unique specified states. Finally,
\lean{HasComplex} and \lean{HasComplex26} say that some set has positive $\phis$. This suffices for the results
that a system has no complex, but exclusion and the rule for ties are not formalised, so every positive claim
about complexes (the monads, and the complexes of the network of threshold units and of the noisy 3-cycle)
rests on PyPhi.

Not formalised are: the one-unit complex of the noisy XOR in Section~\ref{sec:same}, whose $\phis$ is
computed with PyPhi; and the computations of Supplementary Texts~\ref{app:census} and~\ref{app:new} (the
censuses, the explicit twins of the doubly noisy swap, of the ring of four and of the network of threshold
units, the twin that follows clamping, the twins with more than two states per unit, and the Walsh-coefficient
computation). The accompanying deposit (Data availability) contains the scripts for these computations, the
scripts and exact rational certificates for Proposition~\ref{prop:certified}, and the PyPhi computations
\citep{Mayner2018}: the noise levels of Figure~\ref{fig:phieps}, Proposition~\ref{prop:f3phi}, the single units
and all isomorphic twins of the minimal pair, the doubly noisy swap, the rings of Figure~\ref{fig:rings}, the
three-unit census and the twins with noisy units of Section~\ref{sec:discussion}, all of them at every state.

\begin{table}[ht]
\centering\small
\begin{tabular}{>{\raggedright}p{0.25\textwidth}>{\raggedright}p{0.2\textwidth}>{\raggedright\arraybackslash}p{0.47\textwidth}}
\toprule
Result & File & Formal statements\\
\midrule
Lemma~\ref{lem:corSC} (background fixed) & \lean{Substrate}, \lean{Subsystems}, \lean{IIT2026} & \lean{corSC},
  \lean{corSC\_on}, \lean{corSC26}, \lean{Feedforward.not\_hasComplex}\\
Proposition~\ref{prop:pair} & \lean{IIT2026}, \lean{SwapXor} & \lean{no\_phi26\_det\_all}, \lean{iso\_noisy},
  \lean{sysPhi26\_noisy\_swap}, \lean{hasPhi26\_noisy\_swap}, \lean{not\_hasPhi26\_noisy\_xor},
  \lean{sysPhi26\_noisy\_swap\_tenth}, \lean{sysPhi26\_le}\\
Proposition~\ref{prop:recoding} & \lean{Substrate}, \lean{Models}, \lean{IIT2026} & \lean{miso\_markovOf},
  \lean{uE\_bij}, \lean{cause\_bij}, \lean{iiE\_bij}, \lean{iiC\_bij}, \lean{specEffect\_bij}, \lean{specCause\_bij},
  \lean{ii26\_bij}\\
Theorem~\ref{thm:noiso} & \lean{Noise}, \lean{Models} & \lean{noise\_recoding\_units},
  \lean{noise\_recoding\_unit\_iso}, \lean{noise\_no\_isomorphic\_feedforward\_twin},
  \lean{lumping\_same\_card\_miso}, \lean{noise\_no\_feedforward\_twin\_same\_units}\\
Propositions~\ref{prop:flag} and~\ref{prop:flagiff} & \lean{Sampler}, \lean{Bounds} & \lean{sampler\_twin},
  \lean{SampleTwin.not\_hasComplex26}, \lean{twin\_imp\_chain}, \lean{mixture}, \lean{chain\_imp\_twin}\\
Theorem~\ref{thm:affine} & \lean{TwoGroups}, \lean{Affine} & \lean{group\_pow2\_triangular},
  \lean{group\_network\_twin}; linear case: \lean{unipotent\_triangular}, \lean{linear\_network\_twin}\\
Theorem~\ref{thm:det} & \lean{Triangular}, \lean{TwoGroups} & \lean{det\_twin\_iff},
  \lean{binary\_feedforward\_order}, \lean{pow2\_order\_triangular}, \lean{iso\_ff\_twin},
  \lean{counter\_realisation}, \lean{binary\_realisation\_involution}; for $f_3$,
  \lean{no\_binary\_feedforward\_cycle}\\
Lemma~\ref{lem:period} & \lean{Triangular} & \lean{triangular\_period\_pow2}\\
Theorem~\ref{thm:tradeoff} & \lean{PriceBound} & \lean{triangular\_glue}, \lean{price\_core},
  \lean{mixture\_price\_bound}, \lean{twin\_price\_bound}, \lean{price\_bound}, \lean{price\_bound\_approx},
  \lean{price\_bound\_quotient}\\
Corollary~\ref{cor:skeleton} & \lean{Affine} & \lean{skeleton\_price}\\
Theorem~\ref{thm:machines} & \lean{TwoGroups}, \lean{PriceBound} & \lean{machine\_only\_if},
  \lean{machine\_only\_if\_group}, \lean{machine\_if}, \lean{machine\_twin\_isomorphic},
  \lean{machine\_price\_bound}\\
Single many-state unit (Section~\ref{sec:choices}) & \lean{Subsystems} & \lean{lumping\_carrier},
  \lean{no\_complex\_carrier}\\
Lemma~\ref{lem:phibound} & \lean{Bounds} & \lean{phi26\_on\_bound}, \lean{ii26On\_bound},
  \lean{phi26\_on\_bound\_follow}, \lean{phi26\_on\_bound\_price}\\
Proposition~\ref{prop:f3phi} & \lean{NoisyCycle3} & \lean{sysPhi26\_noisy\_f3}, \lean{sysPhi26\_noisy\_f3\_swap},
  \lean{hasPhi26\_noisy\_f3}\\
Corollary~\ref{cor:phi} & \lean{NoisyCycle3} & \lean{noisy\_f3\_phi\_ge\_eps}, \lean{noisy\_f3\_twin\_size},
  \lean{noisy\_f3\_twin\_size\_log}\\
Proposition~\ref{prop:certified} & \lean{Certificates} & \lean{cert\_f3\_4\_lo\_ok} (and five more
  certificates), \lean{noisy\_f3\_4bits\_twin}, \lean{noisy\_f3\_5bits\_twin}, \lean{z3\_4bits\_twin}\\
Lemma~\ref{lem:propagation}, Theorem~\ref{thm:z3} & \lean{Z3} & \lean{z3\_map}, \lean{z3\_lumping},
  \lean{z3\_chain}, \lean{z3\_twin}, \lean{z3\_twin\_2m}, \lean{z3\_bits\_bound}, \lean{odd\_stay},
  \lean{z3\_optimal}, \lean{z3\_price}\\
Agreement with \citet{Mayeux2026} & \lean{Bridge} & \lean{sysPhi\_isGreatest}, \lean{hasPhi\_iff\_integ}\\
\bottomrule
\end{tabular}
\caption{Results and their counterparts in the Lean library.}\label{tab:formal}
\end{table}

\section{The worked example in full}\label{app:worked}

\emph{Notation.} As in IIT, $\phis$ names the measure and $\phis(s)$ is its
value when the system is in state~$s$ \citep[Eq.~26]{Albantakis2023}; likewise $\ii(s)$ and $\Phi(s)$.
For a set of units $A$ inside a larger system in state~$s$ we write $\phis(A,s)$ (IIT writes $\phis$ of
the set in its state). Like \citet[p.~11]{Marshall2026}, we omit the state when it is clear, and only
for values that are the same at every state. IIT marks the specified states and the minimum partition
with a prime ($s'_e$, $s'_c$, $\theta'$); we write $s_e$, $s_c$ and $\theta^*$, and keep the prime for
the next time step.
\citet[note~xi]{Tononi2025} describe the choice of the specified states as maximising the smaller of
specification and differentiation. For the whole systems of this paper both rules choose the same states;
we have not compared them for sets of units with a background.

This is the calculation of Box~\ref{box:iit} for the noisy swap, step by step. From the state $s=ab$ the
system moves to $ba$ with probability $1-\varepsilon$ and to $b\bar a$ with probability $\varepsilon$.
Every state has the unconstrained probability $q=\frac14$.
\begin{itemize}
\item \emph{Specification.} For the candidate effect $ba$ the specification is
  $(1-\varepsilon)\log\frac{1-\varepsilon}{1/4}=(1-\varepsilon)\log(4(1-\varepsilon))$; for $b\bar a$
  it is $\varepsilon\log(4\varepsilon)$, which is smaller because $\varepsilon<\frac12$. So
  $s_e=ba$. On the cause side the most likely previous state is $ba$, with $c(ba\mid ab)=1-\varepsilon$,
  and the cause specification takes the same value. For $\varepsilon=0.1$: $0.9\log3.6\approx1.663$
  ibits.
\item \emph{Differentiation.} $-\log(1-\varepsilon)$ on both sides; for $\varepsilon=0.1$,
  $-\log0.9\approx0.152$ ibits.
\item \emph{Integration.} There are three distinct cuts. Cutting the connection $U_1\to U_2$
  turns $u_2'$ into a fair coin, while $u_1'$ is unaffected, so the specified effect $ba$ has
  partitioned probability $1\cdot\frac12$. Cutting $U_2\to U_1$ turns $u_1'$ into a fair coin instead:
  probability $\frac12(1-\varepsilon)$. Cutting both connections gives probability $\frac14$. The cause
  side gives the same values. In general the first partition, which cuts the input of the noisy unit,
  loses least per connection, so it is $\theta^*$, with
  $\varphi(s,\theta^*)=(1-\varepsilon)\log(2(1-\varepsilon))$.
\item \emph{Result.} At every state, $\phis(s)=\min\{(1-\varepsilon)\log(2(1-\varepsilon)),\
  (1-\varepsilon)\log(4(1-\varepsilon)),\ -\log(1-\varepsilon)\}=\min\{(1-\varepsilon)\log(2(1-
  \varepsilon)),\ -\log(1-\varepsilon)\}$, since the middle term always exceeds the first.
\end{itemize}
For the XOR, its second unit on its own has specification $(1-\varepsilon)\log(2(1-\varepsilon))$, since
$q=\frac12$, and differentiation $-\log(1-\varepsilon)$, so its $\phis$ equals that of the whole swap
at every state.

\paragraph{The swap and the XOR in the literature.} The deterministic swap is the ``couple''
of \citet[Fig.~2A]{Balduzzi2008}, the ``dyad'' of \citet[Sect.~4 and App.~A]{Chalmers2022} and
of \citet{McQueen2026}, who find $\Phi=4$ for it in the 2023 formulation, and the ``photodiode'' of
\citet[Table~1]{Hanson2023}. \citet[Figs.~5 and~6]{Griffith2014} and \citet[Table~1]{Griffith2026} list the
deterministic swap, the deterministic XOR and a 3-cycle with a fixed point (our $f_3$ after renaming the
states) among the systems of two units, as GET-GET, XOR-KEEP and XOR-GET; in the 2023 formulation the cause-side integration $\varphi_c$, averaged over the states, is 2 for the
swap and 0 for the XOR
\citep[Table~1]{Griffith2026}. None of these works relates the systems by a recoding.
\citet[Fig.~2a]{Tanabe2027} compares the doubly noisy swap with two self-copying units that make the
same predictions from the states $00$ and $11$; the two systems differ in $\phis$, but no renaming of the
states turns one into the other.

\end{document}